\documentclass[aps,prx,reprint,superscriptaddress,nofootinbib,floatfix]{revtex4-2}

\usepackage[utf8]{inputenc}
\usepackage[T1]{fontenc}
\usepackage{amsmath,amssymb,bm}
\usepackage[dvipsnames]{xcolor}
\usepackage{graphicx}
\usepackage{hyperref}
\hypersetup{colorlinks=true,linkcolor=blue!55!black,
            citecolor=blue!55!black,urlcolor=blue!55!black}
\usepackage{braket}
\usepackage{physics}
\usepackage{here}
\usepackage{orcidlink}

\renewcommand{\d}[0]{\mathrm{d}}

\begin{document}
\title{Non-Markovianity as a Resource for Continuous Sensing}
\author{Jan Carlo Schumann\,\orcidlink{0009-0001-7005-2944}}
\email{jan.schumann@itp.uni-tuebingen.de}
\affiliation{Institut f\"ur Theoretische Physik and Center for Integrated Quantum Science and Technology, Universit\"at T\"ubingen, Auf der Morgenstelle 14, 72076 T\"ubingen, Germany}
\author{Robert Mattes\,\orcidlink{0009-0005-1257-2027}}
\affiliation{Institut f\"ur Theoretische Physik and Center for Integrated Quantum Science and Technology, Universit\"at T\"ubingen, Auf der Morgenstelle 14, 72076 T\"ubingen, Germany}
\author{Albert Cabot\,\orcidlink{0000-0001-7440-2254}}
\affiliation{Institute for Cross-Disciplinary Physics and Complex Systems (IFISC) UIB-CSIC,
Campus Universitat Illes Balears, 07122 Palma de Mallorca, Spain}
\author{Igor Lesanovsky\,\orcidlink{0000-0001-9660-9467}}
\affiliation{Institut f\"ur Theoretische Physik and Center for Integrated Quantum Science and Technology, Universit\"at T\"ubingen, Auf der Morgenstelle 14, 72076 T\"ubingen, Germany}
\affiliation{School of Physics and Astronomy and Centre for the Mathematics and Theoretical Physics of Quantum Non-Equilibrium Systems, University of Nottingham, Nottingham, NG7 2RD, United Kingdom}
\author{Parvinder Solanki\,\orcidlink{0000-0001-7477-4453}}
\email{parvindersolanki@iist.ac.in}
\affiliation{Department of Physics, Indian Institute of Space Science and Technology, Thiruvananthapuram, Kerala 695547, India}
\date{\today}

\begin{abstract}
    Quantum systems are typically not perfectly isolated from their surroundings. 
    As a consequence, information continuously leaks to the environment, where it can be gathered and processed. In particular, it can be used to estimate unknown system parameters.
    Existing frameworks describing such continuous sensing protocols typically rely on memoryless, Markovian reservoirs.
    In this work, we explore this concept in a non-Markovian setting. 
    Building on the hierarchical equations of motion, we develop an efficient framework for computing the attainable information content and ultimate precision limits.
    We demonstrate that environmental memory significantly improves the achievable parameter estimation precision.
    Surprisingly, this enhancement can be exploited to mitigate the detrimental effect of imperfect detectors, a key limitation in realistic experiments. 
    Moreover, in the many-body setting, environmental memory and collective effects combine as complementary, independently tunable resources for enhancing the estimation precision.
    Our results establish a general framework for continuous sensing with non-Markovian environments and highlight how structured reservoirs can be harnessed for quantum sensing.
\end{abstract}

\date{\today}

\maketitle 

\section{Introduction}
    Quantum metrology is among the most established branches of quantum technology, with applications ranging from atomic clocks and magnetometers to gravitational wave detectors~\cite{giovannetti_advances_2011, QuantumSensingReview, RevModPhysEntanglement, AtomicClocks2, magnetometry, abadie_gravitational_2011}. In all of these cases, the ultimate goal is to exploit the properties of quantum systems, for example, emerging entanglement~\cite{HLvsSQL, RevModPhysEntanglement}, quantum coherence~\cite{QuantumSensingReview, ColloqQCoherence}, or the enhanced susceptibility of systems close to criticality~\cite{CriticalityEnhancedContinuous,CriticalityForEstimation, IgorUnravLimit, MONTENEGRO20251}, to estimate unknown parameters encoded in the system as precisely as possible.  
    In realistic settings, quantum systems inevitably interact with their surrounding environment~\cite{breuerOQS, WisemanMilburn}.
    The resulting output field provides a natural channel to monitor the system while simultaneously containing information about its parameters~\cite{WisemanMilburn, GammelmarkMolmerTau, GammelmarkMolmerUnravLimit}.
    Building on these observations, time-continuous measurement schemes have been proposed~\cite{GammelmarkMolmerTau, GammelmarkMolmerUnravLimit, MolmerHD, MolmerPD, GutaContinSensing, Albarelli_2017, Albarelli} and successfully realized~\cite{hacohen-gourgy_quantum_2016, HamiltonianFromMonitoring, PhysRevLett.104.013601}. These protocols rely on the continuous monitoring of the output of the quantum system, allowing part of the information that would otherwise be lost to the environment to be recovered from the resulting measurement record. 

    Most current studies utilize a framework for describing such protocols which assumes that the environment carries no memory of past interactions with the system (termed Markovian) and is described by a Lindblad master equation~\cite{breuerOQS, lindblad_generators_1976, GKS_Generator}. Under the assumption of such a structureless bath, information can only flow from the system to the environment and never return~\cite{QFIFlowDifferentEnvironments,ColloquiumNM, BLP_measure}. 
    In practice, this condition cannot always be fulfilled, as strong system-bath interactions or structured environments lead to a violation of the required strict separation of timescales~\cite{deVega}.
    While the resulting environmental memory complicates the theoretical description of the system, it has repeatedly been identified as a resource for quantum technologies~\cite{bylicka_non_markovianity_2014, reich_exploiting_2015, laine_nonlocal_2014}, including, in particular, the field of quantum metrology~\cite{QuantumMetrologyNonMarkovianEnvs, UltimatePrecLimitsNoisyFrequEst, MemoryMetrology}. 
    However, whether this advantage of environmental memory carries over to \textit{continuously monitored} non-Markovian systems has not been established and is addressed in this work.

\begin{figure}
        \centering
        \includegraphics{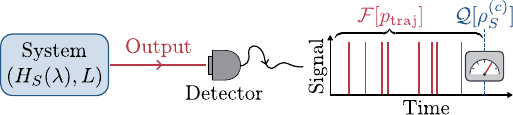}
        \caption{\textbf{Continuous sensing protocol}. The output of an open quantum system, described by the parameter-dependent Hamiltonian $H_S(\lambda)$ and system-environment coupling operators $L$, is continuously monitored by a detector. Subsequently, a strong projective measurement is performed on the system. Both the resulting classical measurement record (e.g., detector clicks when a photon is detected) and the final strong measurement carry information about the unknown parameter $\lambda$, quantified by the classical FI $\mathcal{F}[p_\text{traj}]$ of the measurement record and the QFI $\mathcal{Q}[\rho^{(c)}_S]$ of the final conditional system state $\rho^{(c)}_S$ after the evolution, respectively.
        Here, $p_\text{traj}$ denotes the probability that the observed trajectory occurs.}
        \label{fig: continuous sensing protocol}
    \end{figure}

    Answering this question in realistic sensing setups requires overcoming two fundamental challenges, spanning both physical constraints and theoretical modeling.
    First, from an experimental standpoint, an observer typically lacks direct access to the modes of the structured environment itself. This leaves a realistic sensing protocol restricted to a classical measurement record collected from the output emitted into the environment and a final strong measurement on the reduced system alone (cf. Fig.~\ref{fig: continuous sensing protocol}). 
    In this setting, finite detection efficiencies inevitably present in realistic experiments diminish the attainable estimation precision, a main limitation of continuous sensing protocols~\cite{FiniteEff1, FiniteEff2, FiniteEff3, mattes2026intermittencymetastabledarkstates}.
    Second, from a theoretical standpoint, computing the information content of individual experimental realizations of non-Markovian systems is non-trivial since established treatments of non-Markovian dynamics such as the hierarchical equations of motion (HEOM)~\cite{TanimuraHEOM1, TanimuraHEOM4, TanimuraHEOMReview} or non-Markovian jump unravelings~\cite{BreuerNonMarkovianTrajectories, NonMarkQuJumps} in general do not admit a direct measurement interpretation~\cite{NoGoGeneralNMTrajectories, Krönke_2012}. 
    While Markovian embedding techniques such as the pseudomode embedding~\cite{PseudomodesGarraway, PseudomodesGarraway2, PseudomodesGarraway3, GeneralizedPseudomodeTheory} or reaction coordinate mapping~\cite{ReacCoord1, ReacCoord2} restore a trajectory description by enlarging the reduced system of interest to absorb the structure of the non-Markovian environment, the propagation of conditional states on this enlarged Hilbert space quickly becomes numerically intractable. 

    In this work, we overcome both challenges by formulating a general framework for continuous sensing with non-Markovian systems within the conditioned HEOM (cHEOM) formalism~\cite{LinkPRX}. 
    By mapping operators in the enlarged Hilbert space of the pseudomode embedding to the HEOM hierarchy~\cite{muller2026onetoonecorrespondencehierarchicalequations, LinkPRX}, the framework allows for efficient computation of both the attainable information content of individual continuous sensing protocols and the accompanying ultimate precision limit. 
    Importantly, this framework is not constrained to specific system classes or measurement schemes, going beyond existing approaches restricted to auxiliary Markovian probe readouts~\cite{ShabaniContMeasureNonMark}, Gaussian systems under Gaussian measurements~\cite{andre2026parameterestimationcontinuouslymonitored}, or ultimate precision limits for continuous sensors subject to unmonitored non-Markovian noise~\cite{YangUltimateLimitUnmonitoredNM}. 

    Applying this framework, we demonstrate that non-Markovian memory effects can significantly enhance the estimation precision of an unknown parameter, even in weak-memory regimes without information backflow.
    Crucially, we show that this gain is of the same order of magnitude as the loss of precision caused by imperfect detection, so that non-Markovian memory effects can serve as a mechanism to compensate for finite detection efficiencies inevitably present in realistic experiments.
    Additionally, we demonstrate that this metrological advantage persists in the many-body setting, where memory and collective effects act as complementary, independently tunable resources for sensing.
    In their entirety, these results establish environmental memory as a practical resource for continuous quantum sensing and provide a versatile numerical tool to explore it across single- and many-body platforms.

    The paper is organized as follows. In Sec.~\ref{sec: theoretical framework}, we develop the theoretical framework for continuous sensing of non-Markovian systems. Section~\ref{sec: single body} applies it to a single emitter, demonstrating that environmental memory can enhance the estimation precision, while Sec.~\ref{sec: many-body} discusses the interplay with collective effects present in many-body systems, showcasing the universal applicability of the approach. In Sec.~\ref{sec: discussion}, we conclude our findings and present an outlook on future research directions.

\section{Continuous sensing with non-Markovian environments}
\label{sec: theoretical framework}
    Consider a system whose dynamics depends on an unknown parameter $\lambda$, which we want to estimate as precisely as possible. 
    The system is coupled to a non-Markovian environment that allows the flow of excitations and information about $\lambda$ from the system to the bath and vice versa, before being irreversibly lost.
    To recover information about $\lambda$ that is emitted into the environment, we consider a continuous sensing protocol in which the system's output is continuously monitored up to a time $t$, yielding a classical measurement record. Subsequently, a final strong measurement is performed on the conditioned state of the reduced system.
    Importantly, this only requires experimental access to the reduced non-Markovian system and the output to the environment in terms of a classical measurement record, without requiring measurements on the (typically inaccessible) full state of the structured environment itself.
    
    To develop an efficient theoretical description of this protocol for non-Markovian systems, we proceed in four steps. 
    First, we briefly review the formalism used to describe the ensemble-averaged dynamics of the system in the presence of a structured bath (Sec.~\ref{sec: HEOM}), before discussing how single experimental realizations can be accessed in this non-Markovian setting (Sec.~\ref{sec: cHEOM}).
    Subsequently, we introduce the tools of parameter estimation for continuously monitored systems (Sec.~\ref{sec: parameter estimation theory}).
    Finally, in Sec.~\ref{sec: HEOM sensing}, we present the developed efficient framework for extracting the information content of $\lambda$ through continuous monitoring in the presence of structured environments, one of the main results of this work.

    \subsection{Pseudomodes and hierarchical equations of motion}
    \label{sec: HEOM}
        \begin{figure}
            \centering
            \includegraphics{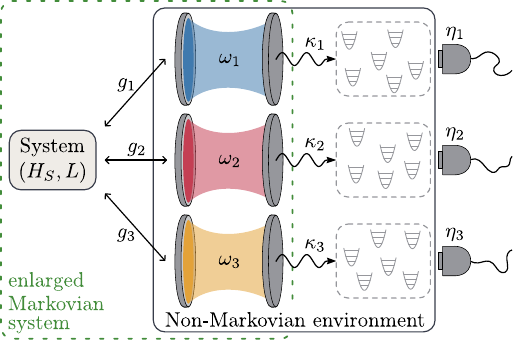}
            \caption{\textbf{Pseudomode embedding and continuous monitoring}. A system governed by the Hamiltonian $H_S$ is coupled to a structured, non-Markovian environment (black box) via the coupling operator $L$. Equivalently, each summand of the decomposition of the bath correlation function in Eq.~\eqref{eq: decomp BCF} can be mapped to a pseudomode with frequency $\omega_j$ that couples to the system with strength $g_j$ and leaks into a Markovian residual environment (dashed grey boxes) at rate $\kappa_j$. The enlarged system (dashed green box) of pseudomodes and the reduced system is thus Markovian and can be described by the Lindblad master equation in Eq.~\eqref{eq: pseudomode master equation}. The output of the pseudomodes into the residual baths is continuously monitored by detectors with associated efficiencies $\eta_j$.}
            \label{fig: pseudomode embedding}
        \end{figure}
        
        We consider a system $S$, described by the Hamiltonian $H_S$, which is linearly coupled to a bosonic bath in equilibrium at zero temperature via the system coupling operator $L$, such that the total Hamiltonian takes the form ($\hbar=1$)
        \begin{align}
        \label{eq: microscopic setup}
            H = H_S + \sum_l \nu_l b_l^\dagger b_l + \sum_l(\tilde{g}_l L b_l^\dagger + \tilde{g}_l^* L^\dagger b_l) \;.
        \end{align}
        Here, $b_l$ $(b_l^\dagger)$ denotes the bosonic annihilation (creation) operator of bath mode $l$ with frequency $\nu_l$ and coupling strength $\tilde{g}_l$.
        The bath's influence on the system is fully characterized by its spectral density ${J(\omega) = 2\pi \sum_l \abs{\tilde{g}_l}^2 \delta(\omega-\nu_l)}$. The same information is contained in its Fourier transform
        \begin{align}
            C(\tau) = \frac{1}{2\pi} \int_{-\infty}^\infty J(\omega) e^{-i\omega\tau} d\omega \;,
        \end{align}
        which is termed the bath correlation function (BCF). The BCF captures how correlations in the bath decay after an interaction with the system. A fast-decaying BCF, associated with a flat spectral density, thus describes a memoryless Markovian system, governed by a Lindblad master equation~\cite{breuerOQS, WisemanMilburn}. 
        Conversely, a structured spectral density gives rise to a finite bath correlation time, leading to non-Markovian dynamics in which the environment retains memory of past interactions with the system~\cite{deVega, ColloquiumNM}.

        To render such non-Markovian dynamics tractable, we assume that the BCF can be decomposed into a sum of $M$ decaying exponentials
        \begin{align}
        \label{eq: decomp BCF}
            C(\tau) = \sum_{j=1}^M G_j e^{-i\omega_j \tau - \kappa_j \abs{\tau}/2}, \hspace{10pt} \omega_j, \kappa_j \in \mathbb{R}, \; G_j \in \mathbb{C}.
        \end{align}
        This decomposition is either exact or numerically exact for a wide range of situations~\cite{correlationFuncs, correlationFuncs2, meier_non-markovian_1999, QutipBoFin}.
        For the sake of clarity, we focus on real and positive weights $G_j > 0$. The extension to $G_j \in \mathbb{C}$ then follows straightforwardly.
        In frequency space, each term of the sum in Eq.~\eqref{eq: decomp BCF} corresponds to a Lorentzian contribution $J_j(\omega) = G_j\kappa_j /[(\omega-\omega_j)^2 + (\kappa_j/2)^2]$ to the spectral density $J(\omega) = \sum_{j=1}^M J_j(\omega)$, centered at $\omega_j$ with full width at half maximum $\kappa_j$.
        
        Provided that the combined spectral density $J(\omega)$ is non-negative, the decomposition in Eq.~\eqref{eq: decomp BCF} is equivalent to replacing the non-Markovian environment by a set of $M$ pseudomodes, which couple to the system and leak into Markovian residual baths at rates $\kappa_j$ (cf. Fig.~\ref{fig: pseudomode embedding})~\cite{PseudomodesGarraway, GeneralizedPseudomodeTheory, TamascelliEquivalence, SubtletiesPMs, muller2026onetoonecorrespondencehierarchicalequations}.
        The evolution of the state of the combined system $\rho_{SC}$, consisting of the reduced system ($S$) and the pseudomodes ($C$), is thus governed by a Lindblad master equation of the form
        \begin{align}
        \label{eq: pseudomode master equation}
            \dot{\rho}_{SC} = -i[H_{SC},\rho_{SC}] + \sum_{j=1}^M \kappa_j \mathcal{D}[a_j]\rho_{SC} \;,
        \end{align}
        with the combined system-pseudomodes Hamiltonian
        \begin{align}
        \label{eq: pseudomode embedding Hamiltonian}
            H_{SC} = H_S + \sum_{j=1}^M \omega_j a_j^\dagger a_j + \sum_{j=1}^M g_j(L a_j^\dagger + L^\dagger a_j)\;.
        \end{align}
        Here, $a_j$ $(a_j^\dagger)$ denotes the bosonic annihilation (creation) operator of the $j$th pseudomode, $\mathcal{D}[O]\rho = O\rho O^\dagger-\frac{1}{2}\{O^\dagger O, \rho\}$ the Lindblad dissipator, and $g_j=\sqrt{G_j}$ the pseudomode coupling strengths.
        Since the pseudomode embedding in Eq.~\eqref{eq: pseudomode master equation} reproduces the BCF in Eq.~\eqref{eq: decomp BCF} exactly, it captures the exact dynamics of the reduced system of the original microscopic model in Eq.~\eqref{eq: microscopic setup}~\cite{TamascelliEquivalence}.
        The coupling between the system and the pseudomode thus enables excitations to be stored in the pseudomodes and return to the system at later times, thereby creating the memory effect of the non-Markovian bath. 
        Simultaneously, the pseudomodes lose excitations to their residual Markovian baths at rates $\kappa_j$, which are then irretrievably lost.
        Tuning the dissipation rates $\kappa_j$ thus allows direct control of the environmental memory, recovering a memoryless Markovian bath in the limit of $\kappa_j \to \infty$ at fixed $g_j^2/\kappa_j$.

        While the pseudomode embedding provides an intuitive picture for environmental memory, propagating the joint system-pseudomode state $\rho_{SC}$ on the composite Hilbert space $\mathcal{H}_S\otimes \mathcal{H}_C$ can become numerically intractable for intricate spectral densities that require larger numbers of pseudomodes and pseudomode truncation depths.
        In an effort to reduce the dimensionality of the problem, one can trace out the pseudomodes
        in a systematic way, which leads to the hierarchical equations of motion (HEOM) for the system of interest~\cite{TanimuraHEOM1, TanimuraHEOM4, TanimuraHEOMReview, LinkPRX, muller2026onetoonecorrespondencehierarchicalequations} (see Appendix~\ref{app: HEOM from pseudomodes})
        \begin{align}
        \label{eq: general HEOM form}
            \dot{\rho}^{(\vec{n},\vec{m})} &= -i[H_S,\rho^{(\vec{n},\vec{m})}]
            -\left(\vec{w}^*\cdot\vec{n} + \vec{w}\cdot\vec{m}\right)\rho^{(\vec{n},\vec{m})} \nonumber\\
            &\hspace{12pt}+\sum_{j=1}^M \Big( g_j^2 n_j L\rho^{(\vec{n}-\vec{e}_j,\vec{m})}
              + g_j^2 m_j \rho^{(\vec{n},\vec{m}-\vec{e}_j)} L^\dagger \nonumber\\
            &\hspace{43pt}+ [\rho^{(\vec{n}+\vec{e}_j,\vec{m})}, L^\dagger]
              + [L, \rho^{(\vec{n},\vec{m}+\vec{e}_j)}] \Big)\nonumber\\
              &\equiv \mathcal{U}\rho^{(\vec{n},\vec{m})}\;.
        \end{align}
        Here, $\vec{w} = (\kappa_j/2 + i \omega_j)\in \mathbb{C}^M$ contains the pseudomode decay rates and frequencies, $\vec{e}_j=(\delta_{jl})$ are unit vectors, $\vec{a}\cdot\vec{b} = \sum_{l}a_l^* b_l$ is the inner product on $\mathbb{C}^M$, and $\mathcal{U}$ is the super-operator that collects all HEOM terms for the sake of brevity.
        Each element $\rho^{(\vec{n},\vec{m})}$ of the hierarchy in Eq.~\eqref{eq: general HEOM form} acts only on the reduced system Hilbert space $\mathcal{H}_S$ and is labelled by two vectors of non-negative integers $\vec{n}=(n_j),\; \vec{m}=(m_j)\in\mathbb{N}_0^M$. 
        
        The state of the reduced system corresponds to the root of the hierarchy, $\rho_S = \rho^{(\vec{0}, \vec{0})}$, while the auxiliary density operators (ADOs) $\rho^{(\vec{n},\vec{m})}$ with $\vec{n},\vec{m}\ne\vec{0}$ encode system-bath correlations of higher order (see Appendix~\ref{app: HEOM from pseudomodes}). 
        To correctly capture the memory effects of a non-Markovian environment, it is therefore necessary to evolve the formally infinite hierarchy in Eq.~\eqref{eq: general HEOM form}, while ultimately using only the root element at the end to compute the physically relevant quantities.
        In practice, the HEOM can be truncated at a finite depth $k_\text{max}$, which amounts to neglecting higher-order bath correlations. 
        Here, we select the triangular truncation ${\rho^{(\vec{n},\vec{m})} = 0 \;\;\forall \vec{n},\vec{m}: \sum_j(n_j+m_j) >k_\text{max}}$, which results in a total of
        \begin{align}
        \label{eq: number ADO states}
            K = \frac{(2M+k_\text{max})!}{(2M)! k_\text{max}!}
        \end{align}
        ADOs.

        Both the pseudomode and HEOM approaches provide a numerically exact description of the \textit{average} non-Markovian system dynamics, analogous to the Lindblad master equation in the Markovian case. However, continuous monitoring protocols rely on monitoring individual stochastic trajectories. 
        In the following section, we therefore discuss how the HEOM framework can be extended to access these single quantum trajectories.

    \subsection{Conditioned non-Markovian dynamics}
    \label{sec: cHEOM}
        General non-Markovian dynamics cannot be unraveled into trajectories with a direct measurement interpretation, since any direct measurement of the bath modes disturbs the environmental memory~\cite{Krönke_2012, NoGoGeneralNMTrajectories}. The underlying idea presented in Ref.~\cite{LinkPRX} is therefore to monitor the output of the pseudomodes into their individual Markovian reservoirs, instead of measuring the pseudomodes themselves (see Fig.~\ref{fig: pseudomode embedding}). 
        In this construction, the experimenter thus does not interfere with the memory effect between the system and the bath captured in the pseudomode state.
        By subsequently tracing out the pseudomodes (analogous to Appendix~\ref{app: HEOM from pseudomodes}), the system dynamics is captured by the computationally more favorable conditioned HEOM~\cite{LinkPRX}.
        
        While this unraveling can always be performed formally, the experimental accessibility of the readout depends entirely on the physical nature of the bath and is not guaranteed for arbitrary setups.
        However, in a broad class of platforms, this requirement is met. 
        Prominent examples include networks of standard single-mode cavity QED, coupled resonator arrays and circuit QED setups~\cite{CircuitQED, CircuitQED2, CircuitQED3}, systems of electrons interacting with damped phonons~\cite{DissipHubbHolsteinMod}, cold-atom systems either immersed in a Bose-Einstein condensate~\cite{BECexample} or coherently coupled to an untrapped level~\cite{untrappedLevel1, untrappedLevel2}, as well as quantum emitters interacting with plasmonic cavities~\cite{PlasmonicCavity}, which can be described using leaky quasinormal modes~\cite{quasinormalModes} (see Appendix~\ref{app: additional Markovian bath} for setups where an additional Markovian channel is monitored).

        Starting from the pseudomode Lindblad master equation~\eqref{eq: pseudomode master equation}, we independently monitor the output of each pseudomode $j$ with corresponding detection efficiency $\eta_j\in[0,1]$.
        Depending on whether one measures directly photons emitted into the environment or the generalized quadratures ${X_{\Phi_j}=a_j e^{-i\Phi_j} + a_j^\dagger e^{i\Phi_j}}$ of the output field, one either performs a photon counting or a homodyne unraveling.
        For the case of homodyne detection (see Appendix~\ref{app: Photodetection} for photodetection), one finds that the evolution of the hierarchy elements $\rho^{(\vec{n},\vec{m})}$ obeys a conditioned HEOM (cHEOM) of the form (see Appendix~\ref{app: Homodyne detection})
        \begin{align}
        \label{eq: conditioned hierarchy homodyne}
            \d\rho^{(\vec{n},\vec{m})} \!&= \mathcal{U}\rho^{(\vec{n}, \vec{m})} \d t
                  -\sum_{j=1}^M \sqrt{\eta_j\kappa_j}\Big\{ \langle X_{\Phi_j}\rangle \rho^{(\vec{n},\vec{m})}\nonumber\\
                  &+\!\frac{i}{g_j} \!\left( \rho^{(\vec{n}+\vec{e}_j,\vec{m})} e^{-i\Phi_j} - \rho^{(\vec{n},\vec{m}+\vec{e}_j)} e^{i\Phi_j}\right)\!\Big\} \d W_j \;.
        \end{align}
        Here, $\d W_j$ denotes the Wiener increment of pseudomode $j$, satisfying $\mathbb{E}[\d W_j]=0$ and $\d W_i \d W_j=\delta_{ij} \d t$. It is connected to the physically measured homodyne current $\d Y_{t,j}$ at the corresponding detector $j$ during the time interval $[t, t+\d t)$ via ${\d Y_{t,j} = \d W_j + \sqrt{\eta_j\kappa_j}\langle X_{\Phi_j}\rangle \d t}$. The expectation value of the generalized quadrature at mode $j$ can be calculated from first-order ADOs according to
        \begin{align}
        \label{eq: quadrature operator from HEOM}
            \langle X_{\Phi_j}\rangle = \frac{1}{ig_j} \Tr[\rho^{(\vec{e_j},\vec{0})} e^{-i\Phi_j} - \rho^{(\vec{0},\vec{e_j})} e^{i\Phi_j}] \;.
        \end{align}
        One immediately notices that the conditioned evolution of the hierarchy in Eq.~\eqref{eq: conditioned hierarchy homodyne} consists of two parts. 
        First, a deterministic part generated by the superoperator $\mathcal{U}$ from Eq.~\eqref{eq: general HEOM form}, which captures the unconditional dynamics.
        Second, stochastic terms $\sim \d W_j$, arising from the measurement backaction on the system due to the continuous monitoring. 
        Averaging over individual realizations (corresponding to omitting all terms $\sim \d W_j$ since $\mathbb{E}[\d W_j]=0$), or not monitoring the output at all ($\eta_j=0 \; \forall j$), recovers the unconditional HEOM from Eq.~\eqref{eq: general HEOM form} as required.

        With this conditional framework in place, which allows us to access individual experimental realizations, we can now ask: How much information about an unknown parameter $\lambda$ can be extracted via continuous monitoring?

    \subsection{Parameter estimation with continuous monitoring}
    \label{sec: parameter estimation theory}
        In a classical parameter estimation problem, information about the unknown parameter $\lambda$ is extracted from a set of measurement outcomes $x$ governed by a conditional probability distribution $p(x|\lambda)$. 
        For $Z$ independent experimental runs, the estimation error $\delta\lambda=\sqrt{\smash[b]{\operatorname{Var}_\lambda(\hat{\lambda})}}$ of any unbiased estimator $\hat{\lambda}$ is lower bounded by the classical Cramér-Rao bound (CRB)~\cite{harald_cramer_mathematical_1946, rao_information_1992}
        \begin{align}
            \delta\lambda \ge \frac{1}{\sqrt{Z\mathcal{F}[p(x|\lambda)]}} \;,
        \end{align}
        where ${\mathcal{F}[p(x|\lambda)] = \mathbb{E}_p[(\partial_\lambda \ln p(x|\lambda))^2]}$ denotes the classical Fisher information (FI).
        In quantum mechanics, a measurement is described by a positive operator-valued measure (POVM) $\{E_x\}$ with outcome probability $p(x|\lambda) = \Tr[E_x\rho_\lambda]$. Optimizing the classical FI over all possible POVMs yields the quantum Fisher information (QFI)~\cite{BraunsteinStatDistance, helstrom_quantum_1969}
        \begin{align}
        \label{eq: definition QFI}
            \mathcal{Q}[\rho_\lambda] = 2 \sum_{p_s + p_t \ne0} \frac{\abs{\bra{\psi_s}\partial_\lambda \rho_\lambda \ket{\psi_t}}^2}{p_s + p_t} \;,
        \end{align}
        where we used the spectral decomposition of the system state ${\rho_\lambda = \sum_s p_s \ketbra{\psi_s}{\psi_s}}$.
        Accordingly, the QFI quantifies the maximum amount of information about $\lambda$ that can be extracted from the state $\rho_\lambda$ through measurements, reflected in the quantum CRB, $\delta\lambda\ge 1/\sqrt{Z\mathcal{Q}[\rho_\lambda]}$.
        For time-continuous estimation strategies, where $t$ denotes the duration of each run, the total experimental duration $T=Zt$ is treated as a resource of the protocol. Intuitively, this takes into account that repeating a shorter protocol many times can outperform a single longer one with a larger net information content. The quantum CRB can then be rewritten as $\delta\lambda\sqrt{T} \ge1/\sqrt{\mathcal{Q}[\rho_\lambda]/t}$, rendering the time-rescaled QFI $\mathcal{Q}/t$ the relevant figure of merit~\cite{Albarelli}.

        If the environment of an open quantum system is left unmonitored (i.e. the detection efficiency is set to $\eta_j=0$), the achievable precision for estimating $\lambda$ is determined by the QFI of the unconditional state $\mathcal{Q}[\rho_S(t)]$.
        Due to the interaction with the environment, some information about $\lambda$ is eventually irretrievably lost to the environment, thus degrading the attainable estimation precision when relying only on system measurements.
        To recover this information, one employs the continuous sensing protocol described at the beginning of Sec.~\ref{sec: theoretical framework} and in Sec.~\ref{sec: cHEOM} (see also Fig.~\ref{fig: continuous sensing protocol}). 
        During each experimental run of duration $t$, the output of the pseudomodes is continuously monitored using a detection scheme $\mathcal{R}$ (for example, homodyne detection or photodetection) with detector efficiencies $\eta=\{\eta_j\}$, producing a classical measurement record with probability $p_\text{traj}$.
        Subsequently, at the final time $t$, a strong measurement is performed on the state of the system $\rho_S^{(c)}(t)$, where the latter is conditioned on the observed measurement record.
        Note that this final measurement acts only on the system, since the pseudomodes, as part of the environment, are typically not accessible to direct measurements (see also Sec.~\ref{sec: cHEOM}).
        Thus, both the measurement record and the result of the final strong measurement contain information about $\lambda$. It is quantified by the classical FI $\mathcal{F}[p_\text{traj}]$ of the measurement record and the QFI $\mathcal{Q}[\rho_S^{(c)}]$ of the conditional system state, respectively (cf. Fig.~\ref{fig: continuous sensing protocol}).
        Here, $p_\text{traj}$ denotes the probability that the trajectory resulting in the conditional system state $\rho_S^{(c)}$ occurs.
        On average, the total information obtained from a single run is thus given by the trajectory-averaged sum of the two contributions. This motivates the definition of an effective QFI for these continuous sensing protocols, which we refer to as the \textit{unraveling QFI} in the following~\cite{Albarelli, Albarelli_2017}
        \begin{align}
        \label{eq: unraveling QFI definition}
            \tilde{\mathcal{Q}}_{\mathcal{R},\eta} = \mathcal{F}[p_\text{traj}] + \sum_\text{traj} p_\text{traj} \mathcal{Q}[\rho_S^{(c)}]\;.
        \end{align}
        Note that $\tilde{\mathcal{Q}}_{\mathcal{R},\eta}$ depends both on the chosen unraveling scheme and the detection efficiency. 
        Regarding the dependence of $\tilde{\mathcal{Q}}_{\mathcal{R},\eta}$ on the chosen unraveling $\mathcal{R}$, two arguments can be made that result in an upper and lower bound for $\tilde{\mathcal{Q}}_{\mathcal{R},\eta}$, respectively.
        First, for any unraveling $\mathcal{R}$, continuous monitoring outperforms or equals measurements on the unconditional state $\rho_S$, so that $\mathcal{Q}[\rho_S]\le \tilde{\mathcal{Q}}_{\mathcal{R},\eta}$~\cite{PhysRevA.93.042121, ExtendedConvexity}.
        Second, we consider the maximum information theoretically available to an experimenter that can optimally measure the joint system-environment state without being restricted to specific unravelings. 
        The associated ultimate QFI ($\mathcal{Q}_U$) thus represents an upper bound on the unraveling QFI ($\tilde{\mathcal{Q}}_{\mathcal{R},\eta}$)~\cite{GammelmarkMolmerUnravLimit}.
        Combining these relations results in a clear ordering of the QFIs of the form
        \begin{align}
        \label{eq: hierarchy of the unraveling QFIs without SC}
            \mathcal{Q}[\rho_S]\le \tilde{\mathcal{Q}}_{\mathcal{R},\eta} \le \mathcal{Q}_U \;.
        \end{align}
        Continuous monitoring therefore never reduces the attainable estimation precision compared to measuring the system alone, but rather allows--in suitable settings--to recover all information about $\lambda$ contained in the system and emitted into the environment (see Sec.~\ref{sec: many-body} for an example).

        In realistic experimental implementations, the main limitation for saturating the upper bound in Eq.~\eqref{eq: hierarchy of the unraveling QFIs without SC} is the finite detection efficiency $\eta$, since typically only a fraction of the system’s output reaches the detector, which is additionally imperfect itself~\cite{FiniteEff1, FiniteEff2, FiniteEff3, mattes2026intermittencymetastabledarkstates}.
        Regarding the dependence of $\tilde{\mathcal{Q}}_{\mathcal{R},\eta}$ on $\eta$, it is conjectured that the unraveling QFI is monotonic with respect to the detection efficiency~\cite{Albarelli} ($\eta_j = \eta \; \forall j$), i.e.,
        \begin{align}
        \label{eq: conjecture detection eff}
            \tilde{\mathcal{Q}}_{\mathcal{R},\eta} \le \tilde{\mathcal{Q}}_{\mathcal{R},\eta'} \quad \text{for} \quad \eta\le \eta' \;.
        \end{align}
        Detection losses therefore always cost estimation precision.
        As we show in Sec.~\ref{sec: single body}, environmental memory can be harnessed to compensate for this loss, one of the main results of this work.
        
        In the following section, we develop a framework for efficiently calculating both non-trivial components in this chain of inequalities in Eq.~\eqref{eq: hierarchy of the unraveling QFIs without SC} for non-Markovian environments, namely the unraveling QFI $\tilde{\mathcal{Q}}_{\mathcal{R},\eta}$ and the ultimate QFI $\mathcal{Q}_U$.

    \subsection{Continuous sensing within the HEOM framework}
    \label{sec: HEOM sensing}
        In this section, we develop an efficient framework for continuous sensing with non-Markovian systems, one of the main results of our work. In particular, we derive how both the unraveling QFI $\tilde{\mathcal{Q}}_{\mathcal{R},\eta}$ and the ultimate QFI $\mathcal{Q}_U$ can be calculated within the cHEOM formalism. 
        The corresponding code implementation, written in Julia~\cite{Julia}, is available online~\cite{schumann2026nonmarkoviansensing}.
        \subsubsection{Unraveling QFI}
        \label{sec: HEOM sensing unraveling QFI}
            To evaluate the unraveling QFI $\tilde{\mathcal{Q}}_{\mathcal{R},\eta}$ defined in Eq.~\eqref{eq: unraveling QFI definition}, we require both the classical Fisher information of the measurement record $\mathcal{F}[p_\text{traj}]$ and the parameter derivative of the conditional state $\partial_\lambda \rho_S^{(c)}$ entering Eq.~\eqref{eq: definition QFI}.
            Following Refs.~\cite{GammelmarkMolmerTau, Albarelli}, we introduce the sensitivity operator
            \begin{align}
            \label{eq: definition tau}
                \tau = \frac{\partial_\lambda \tilde{\rho}_S^{(c)}}{\Tr_S[\tilde{\rho}_S^{(c)}]},
            \end{align}
            where $\tilde{\rho}_S^{(c)}$ denotes the unnormalized conditional state of the reduced system, which is related to the normalized conditional state via $\rho_S^{(c)} = \tilde{\rho}_S^{(c)}/\Tr_S[\tilde{\rho}_S^{(c)}]$.
            Additionally, we notice that the probability for a given trajectory is given by the trace of its unnormalized conditional state, since $p_\text{traj} = \Tr_{SC}[\tilde{\rho}_{SC}^{(c)}] = \Tr_{S}[\tilde{\rho}_{S}^{(c)}]$~\cite{GammelmarkMolmerTau}.
            Using ${\partial_\lambda \ln p_\text{traj} = \Tr_S[\partial_\lambda \tilde{\rho}_S^{(c)}]/\Tr_S[\tilde{\rho}_S^{(c)}] = \Tr_S[\tau]}$ and applying the quotient rule to $\partial_\lambda \rho_S^{(c)} = \partial_\lambda(\tilde{\rho}_S^{(c)}/\Tr_S[\tilde{\rho}_S^{(c)}])$, we find that both components of the unraveling QFI $\tilde{\mathcal{Q}}_{\mathcal{R},\eta}$ can be expressed solely in terms of $\rho_S^{(c)}$ and $\tau$
            \begin{equation}
                \begin{aligned}
                    \label{eq: FI and d_rho from tau}
                    \mathcal{F}[p_\text{traj}] &= \mathbb{E}_\text{traj}\Big[\Tr_S[\tau]^2\Big]\;,\\ \partial_\lambda \rho_S^{(c)} &= \tau - \Tr_S[\tau]\rho_S^{(c)} \;.
                \end{aligned}
            \end{equation}
            Yet, evaluating Eq.~\eqref{eq: definition tau} naively by propagating both $\tilde{\rho}_S^{(c)}$ and $\partial_\lambda\tilde{\rho}_S^{(c)}$ independently is numerically unstable since the trajectory probability $p_\text{traj} = \Tr_S[\tilde{\rho}_S^{(c)}]$ decays exponentially with time.
            In the Markovian pseudomode embedding in Eq.~\eqref{eq: pseudomode master equation}, this can be circumvented by applying a Kraus-operator update algorithm presented in Ref.~\cite{Albarelli} to the joint sensitivity operator $\tau_{SC} = \partial_\lambda \tilde{\rho}_{SC}^{(c)}/\Tr_{SC}[\tilde{\rho}_{SC}^{(c)}]$, and subsequently tracing out the pseudomode degrees of freedom $\tau = \Tr_C[\tau_{SC}]$. 
            However, propagating $\rho_{SC}^{(c)}$ and $\tau_{SC}$ for finite detection efficiencies in the joint system-pseudomode Hilbert space $\mathcal{H}_S \otimes \mathcal{H}_C$ can be numerically challenging or even become intractable since the dimension scales exponentially in the number of pseudomodes $M$. 
            
            To overcome this exponential scaling, we formulate the evolution of $\tau$ directly within the cHEOM framework, taking advantage of the entailed reduced dimensionality (see Appendix~\ref{app: comparison approaches} for a detailed efficiency comparison of the two frameworks).
            Analogous to the mapping of the conditional state $\rho_S^{(c)}$ to a hierarchy of conditioned ADOs in Eq.~\eqref{eq: conditioned hierarchy homodyne}, we map $\tau$ onto a sensitivity hierarchy of the form
            \begin{align}
            \label{eq: definition tau hierarchy}
                \tau^{(\vec{n}, \vec{m})} = \frac{\partial_\lambda \tilde{\rho}^{(\vec{n}, \vec{m})}}{\Tr_S[\tilde{\rho}^{(\vec{0}, \vec{0})}]} \;,
            \end{align}
            where $\tilde{\rho}^{(\vec{n}, \vec{m})}$ denotes the unnormalized conditional ADO hierarchy with root $\tilde{\rho}^{(\vec{0}, \vec{0})} = \tilde{\rho}_S^{(c)}$ and associated trajectory probability $p_\text{traj} = \Tr_S[\tilde{\rho}^{(\vec{0}, \vec{0})}]$.
            Analogous to the HEOM, each hierarchy element $\tau^{(\vec{n}, \vec{m})}$ acts only on the reduced system Hilbert space $\mathcal{H}_S$ by construction. 
            While the higher-tier ADOs track how the parameter sensitivity builds up across the system-bath correlations, the root of the hierarchy directly corresponds to the sensitivity operator
            \begin{align}
                \tau^{(\vec{0}, \vec{0})} = \frac{\partial_\lambda\tilde{\rho}_S^{(c)}}{p_\text{traj}} = \Tr_C[\tau_{SC}] = \tau \;.
            \end{align}
            In order to obtain a closed, numerically stable equation of motion for the sensitivity hierarchy $\tau^{(\vec{n}, \vec{m})}$ that does not require evaluating the vanishing norm $p_\text{traj}$ or unnormalized operators, we differentiate the unnormalized conditioned HEOM with respect to $\lambda$ and apply Itô's quotient rule to Eq.~\eqref{eq: definition tau hierarchy} (see Appendices~\ref{app: Homodyne detection} and \ref{app: Photodetection} for homodyne detection and photodetection, respectively).
            While we assume here that $\lambda$ is encoded solely in the system Hamiltonian $H_S(\lambda)$ for the sake of concreteness, the extension to sensing arbitrary parameters follows straightforwardly.
            For the case of homodyne detection, where the generalized output field quadratures $X_{\Phi_j}$ are monitored at detection efficiencies $\eta_j$, we find
            \begin{align}
            \label{eq: tau evolution homodyne}
                \d\tau^{(\vec{n},\vec{m})} &= \left(\mathcal{U}\tau^{(\vec{n}, \vec{m})} -i[\partial_\lambda H_S(\lambda), \rho^{(\vec{n},\vec{m})}]\right)\d t \nonumber \\
                  &-\sum_{j=1}^M \sqrt{\eta_j\kappa_j}\Big\{ \langle X_{\Phi_j}\rangle \tau^{(\vec{n},\vec{m})}\\
                  &+\frac{i}{g_j} \left( \tau^{(\vec{n}+\vec{e}_j,\vec{m})} e^{-i\Phi_j} - \tau^{(\vec{n},\vec{m}+\vec{e}_j)} e^{i\Phi_j}\right)\Big\}\d W_j \;, \nonumber
            \end{align}
            where the super-operator $\mathcal{U}$, the Wiener increments $\d W_j$ and quadrature expectation values $\langle X_{\Phi_j}\rangle$ are those of Eq.~\eqref{eq: conditioned hierarchy homodyne}.
            Crucially, the stochastic evolution equation for the sensitivity hierarchy in Eq.~\eqref{eq: tau evolution homodyne} only depends on the normalized hierarchies $\rho^{(\vec{n},\vec{m})}$ and $\tau^{(\vec{n},\vec{m})}$ itself, ensuring numerical stability. 
            Comparing with the conditioned hierarchy for the normalized state in Eq.~\eqref{eq: conditioned hierarchy homodyne}, one immediately finds the same structure, with an additional source term $-i[\partial_\lambda H_S(\lambda), \rho^{(\vec{n},\vec{m})}]$.
            The same structural correspondence holds for photodetection (see Appendix~\ref{app: Photodetection}).
            At any time, the unraveling QFI can be computed directly via the root elements $\rho_S^{(c)}=\rho^{(\vec{0}, \vec{0})}$ and $\tau = \tau^{(\vec{0},\vec{0})}$ and by inserting them into Eq.~\eqref{eq: FI and d_rho from tau}.

            With this framework in place for the unraveling QFI $\tilde{\mathcal{Q}}_{\mathcal{R},\eta}$, we now turn to the ultimate QFI $\mathcal{Q}_U$.

        \subsubsection{Ultimate QFI}
        \label{sec: ultimate QFI}
            The maximal information about the unknown parameter $\lambda$ that can be extracted from the system and structured environment is given by the QFI of the pure global state $\ket{\Psi_\lambda(t)} = e^{-iH(\lambda)t}\ket{\psi_0}_S\ket{\text{vac}}_\text{Env}$, with $H$ from Eq.~\eqref{eq: microscopic setup}.
            This ultimate QFI can be computed via the overlap of two global states whose evolution depends on different values of $\lambda$ according to~\cite{GammelmarkMolmerUnravLimit}
            \begin{align}
            \label{eq: general form ultimate QFI}
                \mathcal{Q}_U(t) = 4\partial_{\lambda_1} \partial_{\lambda_2} \ln\abs{\Theta(\lambda_1, \lambda_2;t)}\Big|_{\lambda_1 = \lambda_2 = \lambda} \;,
            \end{align}
            with $\Theta(\lambda_1, \lambda_2;t)=\braket{\Psi_{\lambda_2}(t)}{\Psi_{\lambda_1}(t)}$.
            For fully Markovian dynamics governed by a Lindblad master equation, which is in our case realized by the pseudomode embedding from Eq.~\eqref{eq: pseudomode master equation}, $\mathcal{Q}_U$ can be computed through a two-sided master equation~\cite{GammelmarkMolmerUnravLimit, IgorUnravLimit}
            \begin{equation}
                \begin{aligned}
                    \label{eq: deformed master equation}
                \dot{\bar{\rho}}_{SC} = &-i\big(H_{SC}(\lambda_1)\bar{\rho}_{SC} - \bar{\rho}_{SC} H_{SC}(\lambda_2)\big)\\
                &+ \sum_{j=1}^M \kappa_j \mathcal{D}[a_j]\bar{\rho}_{SC} \;,
                \end{aligned}
            \end{equation}
            and $\Theta(\lambda_1, \lambda_2;t) = \Tr_{SC}[\bar{\rho}_{SC}]$ in Eq.~\eqref{eq: general form ultimate QFI}.
            For sufficiently long times $t$, $\Theta$ is then dominated by the contribution of the eigenvalue of the deformed generator with the largest real part $\xi_0(\lambda_1,\lambda_2)$, such that $\mathcal{Q}_U(t) \sim \bar{r}t + O(1)$ with~\cite{GammelmarkMolmerUnravLimit}
            \begin{align}
            \label{eq: ultimate QFI rate}
                \bar{r} = 4 \partial_{\lambda_1} \partial_{\lambda_2} \Re\{\xi_0(\lambda_1, \lambda_2)\}\Big|_{\lambda_1 = \lambda_2 = \lambda} \;.
            \end{align}
            In this long-time regime, the ultimate QFI thus admits a linear scaling with the measurement time, or equivalently, a constant QFI rate $\mathcal{Q}_U/t\xrightarrow{t\to \infty}\bar{r}$.
            However, since this approach again requires propagating elements of the large joint system-pseudomode Hilbert space $\mathcal{H}_S\otimes \mathcal{H}_C$, we seek a corresponding description that exploits the computationally more favorable scaling of the HEOM.

            We immediately notice that since $\Theta(\lambda_1, \lambda_2;t) = \Tr_{SC}[\bar{\rho}_{SC}] = \Tr_S[\bar{\rho}_S]$, it is sufficient to focus on the two-sided dynamics of the reduced system.
            Tracing out the pseudomodes from the deformed master Eq.~\eqref{eq: deformed master equation} in a systematic way yields the deformed HEOM (see Appendix~\ref{app: HEOM from pseudomodes})
            \begin{align}
            \label{eq: deformed HEOM}
                \dot{\bar{\rho}}^{(\vec{n},\vec{m})} = &-i(H_S(\lambda_1 )\bar{\rho}^{(\vec{n},\vec{m})} -  \bar{\rho}^{(\vec{n},\vec{m})}H_S(\lambda_2)) \nonumber\\
                &-\left(\vec{w}^*\cdot\vec{n} + \vec{w}\cdot\vec{m}\right)\bar{\rho}^{(\vec{n},\vec{m})} \nonumber\\
                &+\sum_{j=1}^M \Big( g_j^2 n_j L\bar{\rho}^{(\vec{n}-\vec{e}_j,\vec{m})}
                  + g_j^2 m_j \bar{\rho}^{(\vec{n},\vec{m}-\vec{e}_j)} L^\dagger \nonumber\\
                &+ [\bar{\rho}^{(\vec{n}+\vec{e}_j,\vec{m})}, L^\dagger]
                  + [L, \bar{\rho}^{(\vec{n},\vec{m}+\vec{e}_j)}] \Big)\;.
            \end{align}
            The corresponding deformed HEOM generator~\cite{SpectralTheoryDebecker, ControllingDebecker}, which can be obtained after stacking all vectorized versions of the hierarchy elements $\bar{\rho}^{(\vec{n},\vec{m})}$ into a single vector, can then be analogously used to determine the ultimate QFI rate $\bar{r}$ from Eq.~\eqref{eq: ultimate QFI rate} via its dominant eigenvalue.
            In Appendix~\ref{app: Benchmark}, we demonstrate that the presented HEOM approach captures both the ultimate QFI $\mathcal{Q}_U$ and its long-time rate $\bar{r}$ exactly.

             Having established a framework for continuous sensing with non-Markovian systems, we now apply it to investigate how environmental memory can be harnessed to enhance the estimation precision under continuous monitoring.

\section{Memory-enhanced continuous sensing in a single-body system}
\label{sec: single body}
    We first discuss the simple setup of a qubit, described by the Hamiltonian
    \begin{align}
    \label{eq: Hamiltonian qubit}
        H_S = \frac{\omega_\text{at}}{2} \sigma_z \;,
    \end{align}
    interacting with a structured environment via the system-environment coupling operator $L=\sigma_-$ [see Fig.~\ref{fig: single qubit setup}(a)]. Here, $\sigma_\alpha$ denotes the Pauli matrix in direction $\alpha\in\{x,y,z\}$, and $\sigma_\pm = (\sigma_x \pm i \sigma_y)/2$.
    The resulting output is continuously monitored via homodyne detection. 
    While the framework presented in Sec.~\ref{sec: HEOM sensing unraveling QFI} permits assigning distinct detection efficiencies to the detectors monitoring the pseudomodes, we assume uniform detector efficiencies $\eta_j=\eta$ in the following for the sake of simplicity. Throughout, we seek to estimate the energy difference $\omega_\text{at}$ between the ground state $\ket{g}$ and the excited state $\ket{e}$.
    However, in order to investigate how environmental memory affects the unraveling QFI, a protocol is needed that tunes only the environment’s memory while keeping the Markovian reference system intact, which we discuss next.

    \subsection{Protocol for tuning the environmental memory}
    \label{sec: isolating memory}
        \begin{figure}
            \centering
            \includegraphics{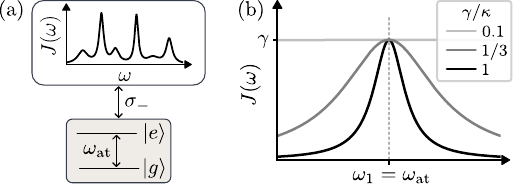}
            \caption{\textbf{Single-qubit setup}. (a) A qubit with level splitting $\omega_\text{at}$ is coupled to a non-Markovian environment with spectral density $J(\omega)$ via the system-environment coupling operator $L=\sigma_-$. (b) Tuning the memory of the environment for a single resonant pseudomode by varying the Lorentzian width $\kappa$ while keeping the Markovian reference dissipation rate $J(\omega_\text{at})=\gamma$ constant. }
            \label{fig: single qubit setup}
        \end{figure}
        
        In this section, we construct a protocol to systematically tune the memory of the environment without altering its Markovian reference.
        Combined with a quantitative measure of non-Markovianity, this framework allows us to isolate and track the role of environmental memory in a controlled manner.
        
        The natural candidates for tuning the memory of the environment are the pseudomode decay rates $\kappa_j$, since they are directly connected to the bath correlation time (see Sec.~\ref{sec: HEOM}).
        However, we need to ensure that only the environment's memory changes when varying the decay rates.
        This then allows for a conclusive comparison of the extractable information for different amounts of environmental memory.
        Upon neglecting all memory effects, the setup for a given set of $\kappa_j$ thus always has to reduce to the same Markovian reference setup described by the same Lindblad master equation.
        
        In this setting, the properties of an environment enter solely through the decay rates $\gamma(\omega_\alpha)$ and Lamb shifts $\delta_{\text{LS}}(\omega_\alpha)$ at the Bohr frequencies $\omega_\alpha$ of the system~\cite{breuerOQS}. 
        The latter are the transition frequencies $\omega_\alpha = \epsilon' - \epsilon$ between eigenvalues $\epsilon', \epsilon$ of $H_S$, mediated by the coupling operator $L$ after decomposing $L=\sum_\alpha L _\alpha$ into eigenoperators of $H_S$ satisfying $[H_S, L_\alpha] = -\omega_\alpha L_\alpha$~\cite{breuerOQS}.
        For an environment that is characterized by a decomposed BCF of the form of Eq.~\eqref{eq: decomp BCF}, one finds
        \begin{equation}
        \label{eq: decay rates and Lamb shifts}
            \begin{aligned}
                \gamma(\omega_\alpha) &= \sum_{j=1}^M \frac{G_j \kappa_j}{\Delta_{j\alpha}^2 + \kappa_j^2/4}=J(\omega_\alpha) \;,\\
                \delta_{\text{LS}}(\omega_\alpha) &= -\sum_{j=1}^M \frac{G_j \Delta_{j\alpha}}{\Delta_{j\alpha}^2 + \kappa_j^2/4} \;,
            \end{aligned}
        \end{equation}
        with the detuning $\Delta_{j\alpha}=\omega_j - \omega_\alpha$ between pseudomode $j$ and Bohr frequency $\omega_\alpha$. 
        Varying the pseudomode widths $\kappa_j$ while holding $J(\omega_\alpha)$ and $\delta_{\text{LS}}(\omega_\alpha)$ fixed thus changes the memory but not the Markovian reference system.
        In particular, we choose the same decay rate at all Bohr frequencies $J(\omega_\alpha)=\gamma$ together with a vanishing Lamb shift $\delta_{\text{LS}}(\omega_\alpha)=0$. 
        In the Markovian limit of a flat spectral density $\gamma/\kappa_j \to 0$, the Markovian reference system is thus described by a Lindblad master equation of the form
        \begin{align}
        \label{eq: Markovian reference system master equation}
            \dot{\rho}_S = -i[H_S, \rho_S] + \gamma \mathcal{D}[L]\rho_S \;.
        \end{align}
        Lowering the pseudomode dissipation rates $\gamma/\kappa_j > 0$ while maintaining $J(\omega_\alpha)=\gamma$ and $\delta_{\text{LS}}(\omega_\alpha)=0$ keeps this reference intact, while adding structure to the spectral density and thus introducing memory to the environment. The influence of the latter on the system dynamics can then be captured by the HEOM introduced in Sec.~\ref{sec: HEOM}.
        
        To measure the degree of memory introduced to the environment when tuning the pseudomode dissipation rates, we employ the non-Markovianity measure introduced in Ref.~\cite{BLP_measure} by Breuer, Laine and Piilo (BLP).
        The BLP measure $\mathcal{N}_\text{BLP}$, defined as
        \begin{align}
        \label{eq: BLP measure}
            \mathcal{N}_\text{BLP} = \max_{\rho_{1,2}(0)} \int_{\sigma>0} dt \sigma(t, \rho_{1,2}(0))\;,
        \end{align}
        with the rate of change of the trace distance $\sigma(t, \rho_{1,2}(0)) = \frac{\d}{\d t}\Tr[\abs{\rho_1 - \rho_2}]/2$,
        detects information backflow from the environment to the system as an increase of the trace distance between two evolving states.

        For the single-qubit case considered in this section, the only relevant Bohr frequency is the qubit frequency $\omega_\text{at}$. For the sake of simplicity, we consider equal widths of all pseudomodes $\kappa_j = \kappa \;\forall j$. As $\kappa$ is tuned, we thus fix the value of the spectral density at the qubit frequency $J(\omega_\text{at}) = \gamma$, which corresponds to the system's decay rate in the Markovian limit, and ensure an always vanishing Lamb shift $\delta_\text{LS}(\omega_\text{at}) = 0$. 
        For a given number of pseudomodes, the latter can always be achieved by placing the pseudomodes symmetrically around $\omega_\text{at}$, while the former requires the coupling strengths $G_j$ to adjust with $\kappa$.
        For instance, in the case of a single pseudomode, eliminating the Lamb shift requires it to be resonant with the system $\omega_1=\omega_\text{at}$, and enforcing $J(\omega_\text{at}) = \gamma$ yields
        \begin{align}
        \label{eq: g(k) single mode}
            g(\kappa) = \sqrt{G(\kappa)} = \sqrt{\gamma \kappa} /2 \;.
        \end{align}
        Decreasing $\kappa$ thus allows for the transition from the Markovian limit of a flat spectral density, governed by the master Eq.~\eqref{eq: Markovian reference system master equation} with the Hamiltonian given in Eq.~\eqref{eq: Hamiltonian qubit} and jump operator $L=\sigma_-$, to a structured one, thereby introducing memory to the environment [see Fig.~\ref{fig: single qubit setup}(b)].
        Analogously, two pseudomodes placed symmetrically around the system frequency $\omega_{1,2} = \omega_\text{at} \mp \Delta$ require equal coupling strengths
        \begin{align}
        \label{eq: g(k) two modes}
            g(\kappa) = \sqrt{\frac{\gamma(\Delta^2 + \kappa^2/4)}{2\kappa}} \;.
        \end{align}
        
        With this protocol at hand for systematically tuning the memory of the environment, we can now investigate the influence of memory on the estimation precision.

    \subsection{Memory-enhanced estimation precision}
    \label{sec: enhanced estimation precision qubit}
        \begin{figure*}
            \centering
            \includegraphics{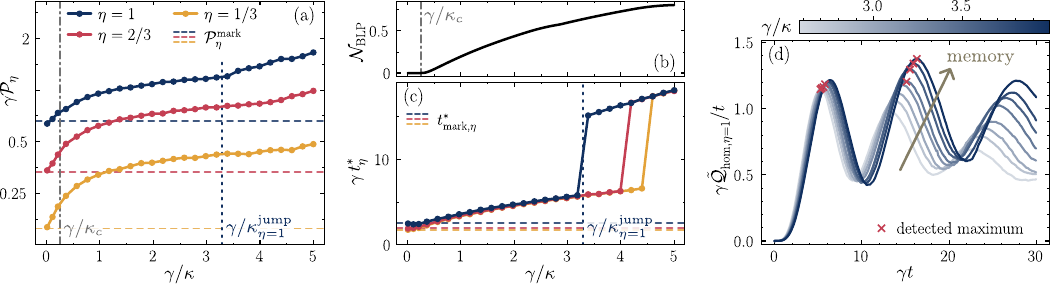}
            \caption{\textbf{Memory-enhanced continuous sensing for a single-pseudomode environment}. (a),(c) The peak height $\mathcal{P}_\eta$ and corresponding optimal measurement time $t_\eta^*$ from Eq.~\eqref{eq: unravling QFI peak and optimal measurement time} of the non-Markovian unraveling QFI for $\eta\in\{\frac{1}{3}, \frac{2}{3}, 1\}$ (indicated by color) as a function of $\gamma/\kappa$ tuning the environmental memory. For every detection efficiency $\eta$, the corresponding Markovian counterparts $\mathcal{P}_\eta^\text{mark}$ and $t_{\text{mark},\eta}^*$ (dashed horizontal lines) are shown, respectively. Additionally, the jump of the peak time to later times is marked exemplarily for $\eta=1$ (blue dashed vertical line). (b) The BLP measure defined in Eq.~\eqref{eq: BLP measure}. The analytical threshold $\gamma/\kappa_c$ for the onset of information backflow $\mathcal{N}_\text{BLP}>0$ is marked (grey dash-dotted) and is also shown for comparison in panel (a). (d) The time-rescaled unraveling QFI for homodyne detection with $\eta=1$ as a function of time for different environmental memory strengths $\gamma/\kappa$ near $\gamma/\kappa_{\eta=1}^\text{jump}$. For each value of $\gamma/\kappa$ the maximum $(t^*_{\eta=1},\mathcal{P}_{\eta=1})$ of $\tilde{\mathcal{Q}}/t$ is marked (red cross). 
            Parameters: $\omega_\text{at} = \omega_1 = 2\gamma$ with time step $\gamma dt = 10^{-5}$, homodyne angle $\Phi=0$, and truncation depth $k_\text{max} = 4$, averaging over $5000$ trajectories.} 
            \label{fig: peak vs memory M1}
        \end{figure*}
        Starting from a fully Markovian environment of the qubit, in this section, we increase the environmental memory in a controlled fashion (see Sec.~\ref{sec: isolating memory}) to study its effects on the extractable information about the unknown parameter $\omega_\text{at}$. 
        As discussed in Sec.~\ref{sec: parameter estimation theory}, the protocol duration must be accounted for as a resource, making the time-rescaled unraveling QFI $\tilde{\mathcal{Q}}/t$ a fair figure of merit. 
        We therefore compare the peak of the time-rescaled unraveling QFI and its position
        \begin{align}
        \label{eq: unravling QFI peak and optimal measurement time}
            \mathcal{P}_\eta = \max_t \frac{\tilde{\mathcal{Q}}_\eta (t)}{t},\qquad t_\eta^* = \arg \max_t \frac{\tilde{\mathcal{Q}}_\eta (t)}{t}
        \end{align}
        to their Markovian counterparts $\mathcal{P}^\text{mark}_{\eta}$ and $t_{\text{mark},\eta}^*$.
        While $\mathcal{P}_\eta$ is directly connected to the maximal precision for determining the unknown parameter, the corresponding optimal measurement time $t_\eta^*$ determines how long the system should be monitored to extract this maximal information content.

        \subsubsection{Single-pseudomode environment}
            \label{sec: single pseudomode}
            We first consider a structured environment captured by a single, resonant pseudomode $\omega_1 = \omega_\text{at}$.
            By decreasing the pseudomode dissipation rate $\kappa$ while keeping the Markovian reference fixed (see Sec.~\ref{sec: isolating memory}), we systematically increase the degree of non-Markovianity, confirmed by the monotonic growth of the BLP measure [Fig.~\ref{fig: peak vs memory M1}(b)].

            As soon as a finite bath correlation time is introduced ($\gamma/\kappa > 0$), we find that the peak of the time-rescaled unraveling QFI $\mathcal{P}_\eta$ surpasses its Markovian reference (horizontal dashed lines) and continues to grow monotonically with increasing memory across all detection efficiencies [Fig.~\ref{fig: peak vs memory M1}(a)]. This confirms that environmental memory serves as a metrological resource: by retaining information that would otherwise be irreversibly lost to a Markovian bath, a structured environment enhances the estimation precision attainable through continuous monitoring protocols. 
            Since the pseudomode itself is never measured, this gain is obtained with the same experimental access as in the Markovian reference, namely the measurement record and the reduced state of the qubit.
            In the Markovian limit $\gamma/\kappa \to 0$, the non-Markovian unraveling QFI converges to its Markovian counterpart, so that $\mathcal{P}_\eta \to \mathcal{P}_\eta^\text{mark}$, confirming the consistency of the memory-tuning protocol.

            \begin{figure*}[!ht]
                \centering
                \includegraphics{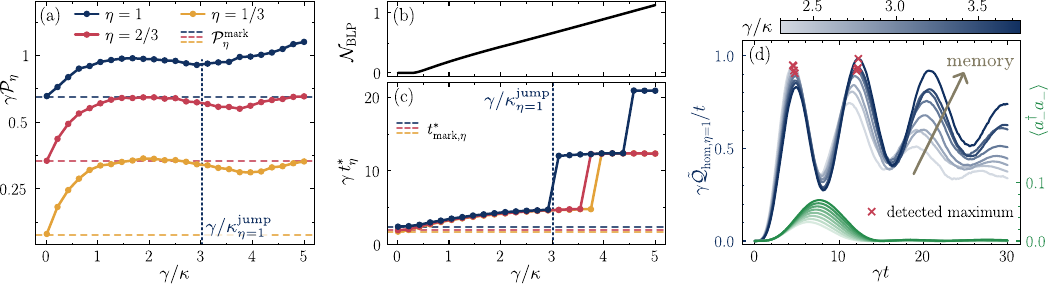}
                \caption{\textbf{Memory-enhanced continuous sensing for a multi-pseudomode environment}. (a),(c) The peak height $\mathcal{P}_\eta$ and corresponding optimal measurement time $t_\eta^*$ from Eq.~\eqref{eq: unravling QFI peak and optimal measurement time} of the non-Markovian unraveling QFI for $\eta\in\{\frac{1}{3}, \frac{2}{3}, 1\}$ (indicated by color) as a function of $\gamma/\kappa$ tuning the environmental memory. For every detection efficiency $\eta$, the corresponding Markovian counterparts $\mathcal{P}_\eta^\text{mark}$ and $t_{\text{mark},\eta}^*$ (dashed horizontal lines) are shown, respectively. Additionally, the first jump of the peak time to later times is marked exemplarily for $\eta=1$ (blue dashed vertical line). (b) The BLP measure defined in Eq.~\eqref{eq: BLP measure}. (d) The time-rescaled unraveling QFI for homodyne detection with $\eta=1$ as a function of time for different environmental memory strengths $\gamma/\kappa$ near $\gamma/\kappa_{\eta=1}^\text{jump}$. For each value of $\gamma/\kappa$ the maximum $(t^*_{\eta=1},\mathcal{P}_{\eta=1})$ of $\tilde{\mathcal{Q}}/t$ is marked (red cross). Additionally, the corresponding dark mode population is shown (green, ascending opacity for growing memory).
                Parameters: $\omega_\text{at} = 20\Delta = 2\gamma$ with time step $\gamma dt = 10^{-5}$, homodyne angle $\Phi=0$, and truncation depth $k_\text{max} = 4$, averaging over $5000$ trajectories.}
                \label{fig: peak vs memory M2}
            \end{figure*}
            
            Additionally, we observe the detrimental effect of reducing the detection efficiency $\eta$ on the attainable estimation precision in Fig.~\ref{fig: peak vs memory M1}(a), in agreement with the conjecture in Eq.~\eqref{eq: conjecture detection eff}.   
            While memory and detection efficiency thus act on the attainable estimation precision in opposite directions, we observe that these two effects are of comparable magnitude, such that an imperfect detector at $\eta=1/3$ (yellow) in the non-Markovian regime ($\gamma/\kappa \gtrsim 1$) already outperforms the corresponding Markovian setup with double its detection efficiency $\eta=2/3$ (red dashed).
            Introducing memory to the environment can thus compensate for the information lost due to finite-efficiency detectors.
            Moreover, the relative gain grows larger as $\eta$ decreases, so that environmental memory compensates most where detection efficiency is worst.
            
            Notably, this metrological advantage due to the environment's memory does not require information backflow, since it appears already in the intermediate regime ${0<\gamma/\kappa<\gamma/\kappa_c}$ [grey dash-dotted line in Fig.~\ref{fig: peak vs memory M1}(a),(b)] where the BLP measure vanishes ${\mathcal{N}_\text{BLP} =0}$. 
            The critical value $\gamma/\kappa_c=1/4$ for the onset of information backflow can be calculated analytically~\cite{ColloquiumNM}, coinciding with the onset of coherent excitation exchange between the system and pseudomode at the vacuum Rabi frequency (see Appendix~\ref{app: role of the QFI terms})
            \begin{align}
            \label{eq: vacuum rabi freq}
                \Omega_R(\kappa) = 2\sqrt{g^2(\kappa) - \frac{\kappa^2}{16}} = \sqrt{\gamma \kappa - \frac{\kappa^2}{4}} \;,
            \end{align}
            using $g(\kappa)$ from Eq.~\eqref{eq: g(k) single mode}.
            Continuous monitoring is thus able to resolve memory effects due to finite bath correlation times that cause no information backflow and are thus invisible to backflow-based witnesses~\cite{BLP_measure, LI20181}.

            Both the precision gain and the form of the corresponding optimal measurement time $t_\eta^*$ [Fig.~\ref{fig: peak vs memory M1}(c)] originate from the oscillatory dynamics of the unraveling QFI $\tilde{\mathcal{Q}}_\eta(t)/t$, as exemplarily visualized in Fig.~\ref{fig: peak vs memory M1}(d) for $\eta=1$.
            One observes that $\tilde{\mathcal{Q}}_\eta(t)/t$ exhibits a ladder of local maxima, which become more pronounced as the environmental memory increases (ascending opacity). Each maximum corresponds to a full excitation exchange cycle between the qubit and the pseudomode, spaced by the excitation-exchange period $2\pi/\Omega_R(\kappa)$ [cf. Eq.~\eqref{eq: vacuum rabi freq}].
            According to Eq.~\eqref{eq: vacuum rabi freq}, increasing the environmental memory by decreasing $\kappa$ at fixed $\gamma$ slows down this exchange and makes it more coherent, since the excitation lost per cycle ${\sim \kappa/\Omega_R(\kappa)}$ decreases. 
            The former is immediately reflected in the $\eta$-independent gradual shift of the maxima to later times in Fig.~\ref{fig: peak vs memory M1}(c), while the latter lengthens the time over which the parameter is imprinted on the emitted light, resulting in a higher information content.

            When a later revival peak overtakes the preceding one at an $\eta$-dependent threshold $\gamma/\kappa_\eta^\text{jump}$ [vertical blue dashed line for $\eta=1$ in Fig.~\ref{fig: peak vs memory M1}(a),(c)], the optimal measurement time $t_\eta^*$ jumps discontinuously to the later peak.
            Reducing the detection efficiency shifts $\gamma/\kappa^\text{jump}_\eta$ towards larger values, since reducing $\eta$ decreases the information contained in the measurement record, which carries an increasingly large share of the attainable information for later revival peaks.

            As a result, environmental memory not only enhances the estimation precision for an unknown parameter, but also influences the optimal measurement time, shifting it to later times compared to the Markovian limit. With these results at hand for a single-pseudomode environment, we now consider the more involved case of a structured environment composed of multiple pseudomodes.

            \subsubsection{Multiple pseudomodes}
            \label{sec: multiple pseudomodes}
                
                Having established that for a single-pseudomode environment, environmental memory can monotonically enhance the sensing precision, we now investigate whether this metrological gain extends to more complex, structured environments.
                To this end, we consider an environment composed of two pseudomodes, detuned symmetrically around the Bohr frequency $\omega_{1,2} = \omega_\text{at}\mp \Delta$ and with equal coupling strengths $g(\kappa)$ given by Eq.~\eqref{eq: g(k) two modes} (see also Sec.~\ref{sec: isolating memory}).

                As in the single-mode case, environmental memory grows monotonically with the bath correlation time $1/\kappa$ [Fig.~\ref{fig: peak vs memory M2}(b)], and the peak of the time-rescaled unraveling QFI $\mathcal{P}_\eta$ surpasses the Markovian limit for all considered detection efficiencies upon introducing memory to the environment ($\gamma/\kappa>0$) [Fig.~\ref{fig: peak vs memory M2}(a)].
                This confirms that the metrological advantage of environmental memory persists in multi-mode environments and can similarly compensate for finite detection efficiencies.

                However, in contrast to the single-pseudomode case, $\mathcal{P}_\eta$ does not increase monotonically but exhibits three different regimes.
                For weak memory $\gamma/\kappa \lesssim 1.5$, $\mathcal{P}_\eta$ monotonically grows for all detection efficiencies, as previously observed for a single pseudomode. Beyond, it develops a shallow local maximum with a subsequent decrease over an intermediate memory window, and ultimately recovers in the regime of strong environmental memory.
                
                The origin of this non-monotonicity lies in the collective interaction between the system and the two pseudomodes.
                In particular, as dictated by ${H_\text{int} = g\sigma_+(a_1 + a_2) + \text{h.c.}}$, the system only couples to the symmetric (bright) superposition of the pseudomodes $a_+=(a_1 + a_2)/\sqrt{2}$ with collectively enhanced strength $\sqrt{2}g$. 
                The antisymmetric (dark) combination $a_-=(a_1 - a_2)/\sqrt{2}$ is decoupled entirely from the system and only populated through the bright mode due to the non-zero detuning $\Delta$ (see Appendix~\ref{app: role of the QFI terms}).
                Information trapped in the dark mode at the time of information backflow into the system thus cannot be transferred back to the qubit, rendering it temporarily inaccessible for the considered continuous measurement protocol.
                It only becomes accessible by first returning to the bright mode and subsequently transitioning back into the system, or by eventually dissipating into the environment on the timescale $\sim1/\kappa$ and being captured by the measurement record.
                
                For large $\kappa$, the fast decay of the pseudomodes prevents significant dark-mode trapping, manifesting in the familiar monotonic increase of $\mathcal{P}_\eta$.
                However, as $\kappa$ is decreased, the increasing pseudomode lifetime leads to a substantial transient population of the dark mode $\langle a^\dagger_- a_-\rangle$ during the first excitation exchange [green curves in Fig.~\ref{fig: peak vs memory M2}(d)], leading to the saturation and decrease of the first revival peak of the unraveling QFI $\tilde{\mathcal{Q}}$ [blue in Fig.~\ref{fig: peak vs memory M2}(d)].
                Only after the second revival peak (which profits from the dissipated information in the measurement record) surpasses the first one at $\gamma/\kappa^\text{jump}_\eta$ [vertical dashed blue in Figs.~\ref{fig: peak vs memory M2}(a),(c)], $\mathcal{P}_\eta$ continues to grow.

                Consequently, although increasing the environmental complexity imprints a richer, non-monotonic structure onto both the peak precision and the optimal measurement time, the overall metrological advantage persists, allowing finite detection inefficiencies to be compensated by a sufficiently structured environment. 
                In the following section, we go beyond a single emitter to investigate the influence of memory on the estimation precision in quantum many-body systems.

\section{Environmental memory and collective effects in many-body systems}
\label{sec: many-body}
    The results obtained in the previous section for single emitters naturally motivate exploring how the discovered metrological gain interplays with collective effects present in many-body quantum systems.
    Such collective effects, which have been identified as metrological resources themselves~\cite{ RevModPhysEntanglement, MONTENEGRO20251}, are particularly pronounced near dissipative phase transitions, where the enhanced susceptibility of the system to parameter changes can be harnessed for criticality-enhanced sensing~\cite{IgorUnravLimit, CriticalityEnhancedContinuous}.
    Time crystals extend this idea from isolated critical points~\cite{montenegro_quantum_2023} to entire non-equilibrium phases, whose persistent oscillations and many-body correlations can be exploited for quantum-enhanced sensing~\cite{TCSensing1, TCSensing2, TCSensing3}, in particular via continuous monitoring of the output to the environment~\cite {CabotSensingBTC, oconnor_attaining_2026}.
    This raises the following two questions: Does the gain from environmental memory found for a single emitter persist in a many-body system, and does it compete with or add to the collective enhancement?
    In this section, we address both these questions for a paradigmatic example system, namely the boundary time crystal (BTC)~\cite{BTCIemini}.

    \subsection{Boundary time crystal}
    \label{sec: BTC}
        The BTC consists of a collection of $N$ spin-$1/2$ systems with level splitting $\omega_\text{at}$, which are subject to a resonant collective drive of strength $\Omega$ captured by the system Hamiltonian ${H_S=\Omega S_x}$ in the rotating frame of the drive. Here, ${S_\alpha = \sum_{i=1}^N \sigma_\alpha^i /2}$ denotes the collective spin operators with Pauli matrices $\sigma_\alpha^i$ of atom $i$ in direction $\alpha\in\{x,y,z\}$ and $S_\pm = S_x \pm iS_y$. 
        Additionally, the system collectively interacts with the environment via the system coupling operator $L = S_-$.
        For a Markovian environment, the dynamics of the BTC is thus governed by the Lindblad master equation~\cite{BTCIemini}
        \begin{align}
        \label{eq: BTC generator}
            \dot{\rho}_S = -i[\Omega S_x, \rho_S] + \frac{\gamma}{S} \mathcal{D}[S_-]\rho_S \;,
        \end{align}
        with the decay rate $\gamma/S$.
        Here, the rescaling of the dissipation rate with the total spin $S=N/2$ is necessary to ensure a well-defined thermodynamic limit ($N\to\infty$).
        In the thermodynamic limit, the system transitions from a dissipation-dominated stationary phase ($\Omega<\gamma$) to a time crystal phase characterized by persistent oscillations of the collective magnetization ($\Omega>\gamma$), which break the continuous time-translational symmetry of the generator in Eq.~\eqref{eq: BTC generator}.

\begin{figure}
        \centering
        \includegraphics{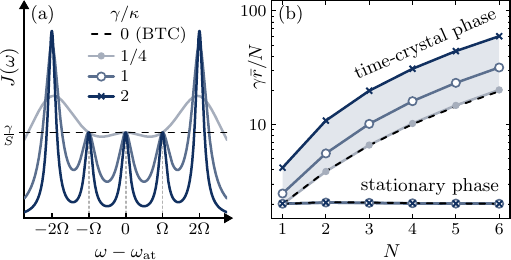}
        \caption{\textbf{Memory enhancement in many-body systems}. 
        (a) Tuning the memory of the BTC's five-pseudomode environment with weights given in Eq.~\eqref{eq: pseudomode weights 5 modes}. The Bohr frequencies $\omega_\alpha$ are marked (vertical grey dashed lines). Memory is increased by decreasing the pseudomode dissipation rate $\kappa$ at fixed $\gamma$ (increasing opacity).
        (b) The ultimate QFI rate $\bar{r}$ from Eq.~\eqref{eq: ultimate QFI rate} via the deformed HEOM generator for the non-Markovian BTC as a function of the system size $N$, rescaled by $N$. The memory of the environment is systematically increased (cf. panel (a) and App.~\ref{app: memory tuning many body}), both in the time-crystal ($\Omega=2\gamma$) and stationary phase ($\Omega = \gamma/2$). The ultimate QFI rate $\bar{r}_\text{mark}$ of the Markovian reference system (BTC) in Eq.~\eqref{eq: BTC generator} is marked (dashed black) in both phases.
        The HEOM truncation depth $k_\text{max}$ is increased until $\bar{r}$ changes by less than $10^{-4}$ (relative), giving $k_\text{max}=5$, $7$--$9$ and $10$--$14$ for $\gamma/\kappa=1/4$, $1$ and $2$ in the time-crystal phase, and $k_\text{max}=5$--$8$ and $5$--$12$ for $\gamma/\kappa=1$ and $2$ in the stationary phase.}
        \label{fig: NonMarkovianBTC}
    \end{figure}

        We now investigate how introducing memory to the environment influences the estimation precision of the collective drive strength $\Omega$ under continuous monitoring, as quantified by the non-Markovian unraveling QFI $\tilde{\mathcal{Q}}_{\mathcal{R},\eta}$ in Eq.~\eqref{eq: unraveling QFI definition}.
        To systematically introduce memory to the environment without changing the underlying Markovian reference system, we resort to the protocol introduced in Sec.~\ref{sec: isolating memory}, keeping the Markovian dissipation rate $\gamma/S=J(\omega_\alpha)$ and the Lamb shift $\delta_{\text{LS}}(\omega_\alpha)=0$ at the system's Bohr frequencies fixed while tuning the dissipation rates of the pseudomodes. 
        Since the BTC system has three distinct Bohr frequencies $\omega_\alpha = 0,\pm\Omega$, a single pseudomode is not able to keep the Markovian reference system fixed while its dissipation rate is varied.
        However, this limitation can be evaded by considering an environment composed of five pseudomodes with equal widths $\kappa$, placed symmetrically around the system frequency $\omega_\text{at}$.
        In Appendix~\ref{app: tuning memory multiple Bohrs}, we show explicitly how this environment can be constructed, and plot the resulting spectral density for different degrees of environmental memory in  Fig.~\ref{fig: NonMarkovianBTC}(a). 
        Decreasing $\kappa$ introduces structure to the spectral density while preserving $J(\omega_\alpha) = \gamma/S$ together with a vanishing Lamb shift $\delta_\text{LS}(\omega_\alpha)=0$.
        According to Eq.~\eqref{eq: Markovian reference system master equation} with $\gamma\to \gamma/S$, this ensures that the Markovian limit ($\gamma/\kappa\to 0$) always recovers the BTC in Eq.~\eqref{eq: BTC generator}.

        Moreover, as proven in Appendix~\ref{app: attainability ultimate QFI rate}, continuous photodetection with unit detection efficiency asymptotically saturates the ultimate bound in Eq.~\eqref{eq: hierarchy of the unraveling QFIs without SC} upon exploiting the symmetric layout of the pseudomodes, such that the time-rescaled unraveling QFI approaches the ultimate QFI rate, $\lim_{t\to\infty}\tilde{\mathcal{Q}}(t)/t = \bar{r}$. 
        Instead of performing the computationally costly trajectory simulations, this allows us to directly assess the long-time sensing performance of the non-Markovian BTC via the ultimate QFI rate $\bar{r}$ from Eq.~\eqref{eq: ultimate QFI rate}.
        Additionally, as demonstrated in Appendix~\ref{app: comparison approaches}, computing $\bar{r}$ with the deformed HEOM generator resulting from Eq.~\eqref{eq: deformed HEOM} is considerably more efficient than the corresponding full deformed pseudomode embedding generator, making it possible to obtain the results presented below. 

    \subsection{Memory enhancement in many-body systems}
    \label{sec: Memory-enhancement in many-body systems}
        We compute the ultimate QFI rate $\bar{r}$ via the deformed HEOM in Eq.~\eqref{eq: deformed HEOM} both in the time-crystalline phase and in the stationary phase while systematically introducing memory to the environment for different system sizes $N$ [cf. Fig.~\ref{fig: NonMarkovianBTC}(b)].
        In the stationary phase ($\Omega=\gamma/2$), memory has no effect on the extractable information about $\Omega$ for all system sizes $N$. 
        Even for strong environmental memory effects, corresponding to small pseudomode dissipation rates $\kappa$, the ultimate QFI rate $\bar{r}$ coincides with the corresponding rate $\bar{r}^\text{mark}$ of the Markovian BTC system in Eq.~\eqref{eq: BTC generator} (black dashed).
        The origin of this insensitivity can be understood from the structure of the stationary state of the system and pseudomodes in the thermodynamic limit $N\to\infty$. 
        In the stationary phase, the collective spin relaxes to a stationary state with $\langle S_-\rangle=-iS\Omega/\gamma$, while each pseudomode settles into a coherent state with amplitude $\alpha_j = -ig_j \langle S_-\rangle /(i\omega_j + \kappa/2)$, such that the combined state is a pure product state. 
        Consequently, the monitored output field of each pseudomode then takes the form of a coherent state with amplitude $\sqrt{\kappa}\alpha_j$, yielding an ultimate QFI rate $\bar{r} = 4\sum_j \abs{\partial_\Omega (\sqrt{\kappa}\alpha_j)}^2=2N/\gamma$.
        Crucially, $\bar{r}$ is independent of $\kappa$, so no memory enhancement in the estimation precision for estimating $\Omega$ can be observed. 
        This intuitive picture carries over to finite system sizes, such that upon rescaling the ultimate rate with the system size in units of $\gamma$, one finds $\gamma\bar{r}/N=2$, in agreement with Fig.~\ref{fig: NonMarkovianBTC}(b).
        
        However, in the time crystal phase ($\Omega=2\gamma$), we find the previously observed enhancement of the estimation precision with increasing environmental memory, as reflected in the increase of the ultimate QFI rate $\bar{r}$ with increasing $\gamma/\kappa$. 
        Importantly, this metrological gain due to memory effects does not compete with the many-body enhancement with the system size $N$. 
        Instead, both effects are multiplicative and can be tuned independently via $\kappa$ and $N$, respectively.
        As $\kappa$ is increased ($\gamma/\kappa\to 0$), $\bar{r}$ smoothly converges to the Markovian limit of the BTC governed by the master Eq.~\eqref{eq: BTC generator}, emphasizing the consistency of the memory-tuning protocol.
        Environmental memory and collective effects thus serve as complementary resources, with memory being effective in the time-crystal phase, where the collective enhancement is strongest.

\section{Discussion and outlook}
\label{sec: discussion}
    In this work, we have developed a framework for continuous quantum sensing with open systems that are coupled to structured, non-Markovian environments. 
    By formulating both the information content of specific continuous sensing protocols and the ultimate precision limit directly within the framework of the hierarchical equations of motion (HEOM), we overcame two key obstacles to modeling realistic non-Markovian sensors.
    First, we took advantage of the fact that the intricate state of the structured environment is typically not experimentally accessible in order to design a more efficient method that gives access to all the relevant quantities.
    Second, we tackled the problem of the exponential Hilbert-space scaling of full pseudomode embeddings by mapping the evolution of the system to the computationally favorable HEOM, while remaining applicable to arbitrary system Hamiltonians and detection schemes without relying on any approximations on system parameters.

    Applying this framework to continuously monitored single emitters, we demonstrated that environmental memory acts as a genuine metrological resource, significantly enhancing the attainable estimation precision compared to a corresponding structureless, Markovian environment.
    Importantly, this enhancement is comparable in magnitude to the loss of precision due to finite-efficiency detectors, a key limitation that is inevitably present in realistic experimental setups. 
    Engineering a structured environment thus provides a viable physical mechanism to compensate for finite detector efficiencies. 
    Going beyond single emitters, we showed that the memory enhancement persists in the many-body setting, acting constructively alongside collective many-body effects and can be tuned independently.

    Our results thus open several promising research directions, both for experimental implementation and theoretical development.
    Since the conditioned HEOM architecture~\cite{LinkPRX} directly models cavity and circuit QED~\cite{CircuitQED, CircuitQED2, CircuitQED3}, trapped-ion and cold atom~\cite{BECexample, untrappedLevel1, untrappedLevel2} and plasmonic resonator~\cite{PlasmonicCavity, quasinormalModes} setups, where bath outputs are routinely monitored, our framework can be immediately applied to optimize the estimation precision and measurement time by tailoring the spectral density in existing experiments.
    This immediately connects the approach to reservoir engineering~\cite{ReservoirEngineering} and to the optimal design of open quantum systems~\cite{DesigningRobert}.
    Moreover, combining monitored structured environments with detection schemes that further process the output before detection, e.g., in a decoder~\cite{YangPRX, CabotSensingBTC}, may help extract even more information from the system.
    In the many-body setting, where environmental memory is known to reshape phase boundaries~\cite{SpectralTheoryDebecker, ControllingDebecker}, the influence of memory on criticality-enhanced sensing~\cite{CriticalityForEstimation, CriticalityEnhancedContinuous} remains to be explored, possibly by exploiting tensor-network representations of the HEOM~\cite{MPSHEOM} to reach larger system sizes. 
    Finally, generalizing the approach to finite-temperature structured environments via the thermofield approach~\cite{ThermoFieldMethod, ThermofielddeVega} or to multi-parameter estimation strategies, where the interplay between memory and the incompatibility of optimal measurements is largely unexplored, could prove an interesting future research direction.

\begin{acknowledgments}
    We are grateful to Fran\c{c}ois Damanet and Baptiste Debecker for fruitful discussions.
    
    AC acknowledges support from both the Spanish Ministerio de Ciencia, Innovación y Universidades and Universitat de les Illes Balears through the Beatriz Galindo programme (BG24/00134). We acknowledge funding from the Deutsche Forschungsgemeinschaft (DFG, German Research Foundation) through the Research Unit FOR 5413, Grant No. 465199066. This work was supported by the QuantERA II programme (project CoQuaDis, DFG Grant No. 532763411) that has received funding from the EU H2020 research and innovation programme under GA No. 101017733. This work was also supported by the ERC grant OPEN-2QS (Grant No. 101164443).
    The authors acknowledge support by the state of Baden-Württemberg through bwHPC and the German Research Foundation (DFG) through grant no INST 40/575-1 FUGG (JUSTUS 2 cluster).
    During the preparation of this manuscript, the authors used Claude (Anthropic) to assist with debugging and refactoring of the numerical simulation code. All artificial intelligence-assisted code changes were verified by the authors, who take full responsibility for the content of this publication.
\end{acknowledgments}

\section*{Data and code availability}
    The data shown in this manuscript and the corresponding simulation scripts are publicly available at~\cite{Zenodo}.
    Additionally, the code implementations of the non-Markovian unraveling QFI and ultimate QFI via the HEOM, written in Julia~\cite{Julia}, are publicly available as a Julia package at~\cite{schumann2026nonmarkoviansensing}.

\appendix

\section{HEOM and deformed HEOM from the pseudomodes}
\label{app: HEOM from pseudomodes}
    In this appendix, we derive the HEOM in Eq.~\eqref{eq: general HEOM form} and the deformed HEOM in Eq.~\eqref{eq: deformed HEOM} by systematically tracing out the pseudomodes from the full embedding master Eqs.~\eqref{eq: pseudomode master equation} and~\eqref{eq: deformed master equation}, respectively.
    We directly treat the general case of $M$ pseudomodes and formulate substitution relations for an arbitrary operator $X$ on the combined Hilbert space $\mathcal{H}_S\otimes \mathcal{H}_C$.

    To trace out the pseudomodes, we use the unnormalized Bargmann coherent states ${\ket{\vec{y}}=\exp\{\sum_j^M y_j a_j^\dagger\}\ket{0} }$ with the vacuum state $\ket{0}$ and $\vec{y}\in \mathbb{C}^M$~\cite{LinkPRX}.
    They obey
    \begin{equation}
    \label{eq:bargmann states}
        \begin{aligned}
        a_j|\vec y\rangle&=y_j|\vec y\rangle,&\qquad a_j^\dagger|\vec y\rangle&=\partial_{y_j}|\vec y\rangle,\\
        \langle\vec y|a_j^\dagger&=y_j^*\langle\vec y|,&\qquad\langle\vec y|a_j&=\partial_{y_j^*}\langle\vec y|,
        \end{aligned}
    \end{equation}
    and resolve the identity such that the partial trace over the pseudomodes becomes $\Tr_C[X] = \mathbb{E}_{\vec{y}}[\bra{\vec{y}}X\ket{\vec{y}}]$ with $\mathbb{E}_{\vec{y}}[F]=\int \prod_j\frac{d^2y_j}{\pi}e^{-|y_j|^2}F$.
    We now introduce the auxiliary operators for an arbitrary operator $X$ on $\mathcal{H}_S\otimes \mathcal{H}_C$ as 
    \begin{align}
    \label{eq: auxiliary operators}
        X^{(\vec{n}, \vec{m})} \!=\! \mathbb{E}_{\vec{y}}\Big[\prod_{j=1}^M (ig_j\partial_{y_j^*})^{n_j} (-ig_j\partial_{y_j})^{m_j} \bra{\vec{y}}X\ket{\vec{y}} \!\Big] ,
    \end{align}
    with $\vec{n}, \vec{m} \in \mathbb{N}_0^M$. 

    With this definition of the auxiliary operators $X^{(\vec{n}, \vec{m})}$, we can now work towards the corresponding equations of motion, i.e. an expression for $\d X^{(\vec{n}, \vec{m})}/\d t$. 
    To this end, it will prove useful to establish some general substitution relations for how the action of the bosonic operators $a_j$ and $a_j^\dagger$ from the left and right on the operator $X$ transforms the auxiliary operators $X^{(\vec{n}, \vec{m})}$. 
    From Eqs.~\eqref{eq:bargmann states} and~\eqref{eq: auxiliary operators} we immediately find that terms $a_jX$ and $Xa_j^\dagger$ give rise to derivatives that raise the corresponding indices $n_j$ and $m_j$ by one, respectively. This yields the first two relations 
    \begin{equation}
    \label{eq: subst rel 1}
        \begin{aligned}
            (a_jX)^{(\vec{n}, \vec{m})} = -\frac{i}{g_j} X^{(\vec{n} + \vec{e}_j, \vec{m})}\;, \\
            (Xa_j^\dagger)^{(\vec{n}, \vec{m})} = \frac{i}{g_j} X^{(\vec{n} , \vec{m}+ \vec{e}_j)} \;.
        \end{aligned}
    \end{equation}
    The term $a_j^\dagger X$ generates a factor $y_j^*$ to the right of the derivatives in Eq.~\eqref{eq: auxiliary operators} (see Eq.~\eqref{eq:bargmann states}).
    Commuting it to the left using the Leibniz rule yields ${(ig_j\partial_{y_j^*})^{n_j}y_j^*X=ig_jn_j(ig_j\partial_{y_j^*})^{n_j-1}X+y_j^*(ig_j\partial_{y_j^*})^{n_j}X}$, where the first term results in $ig_jn_jX^{(\vec{n}-\vec{e}_j,\vec{m})}$. The remaining factor $y_j^*$ in the second term is then removed by partial integration and vanishing boundary terms, which yields $(i/g_j)X^{(\vec{n},\vec{m}+\vec{e}_j)}$.
    Applying $a_j$ from the right follows analogously, leading to the remaining two relations 
    \begin{equation}
    \label{eq: subst rel 2}
        \begin{aligned}
            (a_j^\dagger X)^{(\vec{n}, \vec{m})}&=ig_jn_j\,X^{(\vec{n}-\vec{e}_j,\vec{m})}+\frac{i}{g_j}\,X^{(\vec{n},\vec{m}+\vec{e}_j)},\\
            (Xa_j)^{(\vec{n}, \vec{m})}&=-ig_jm_j\,X^{(\vec{n},\vec{m}-\vec{e}_j)}-\frac{i}{g_j}\,X^{(\vec{n}+\vec{e}_j,\vec{m})} \;.
        \end{aligned}
    \end{equation}
    Since the map established by Eqs.~\eqref{eq: subst rel 1} and~\eqref{eq: subst rel 2} is linear and time-independent, it commutes with the time derivative. 

    For obtaining the HEOM, which capture the evolution of the system state, we thus simply consider $X=\rho_{SC}$ and apply the relations in Eqs.~\eqref{eq: subst rel 1} and~\eqref{eq: subst rel 2} to the pseudomode master Eq.~\eqref{eq: pseudomode master equation}. This directly yields the HEOM presented in Eq.~\eqref{eq: general HEOM form}.
    From the definition of the auxiliary density operators $\rho^{(\vec{n},\vec{m})}$ following Eq.~\eqref{eq: auxiliary operators}, we can additionally establish a connection between their traces and the normal-ordered pseudomode moments of the form
    \begin{align}
    \label{eq: connection ADOs PM}
        \Tr_S\big[\rho^{(\vec{n}, \vec{m})}\big]\!=\!\prod_{j}(ig_j)^{n_j}(-ig_j)^{m_j}\Big\langle\!\prod_{k}(a_k^\dagger)^{m_k}a_k^{n_k}\!\Big\rangle.
    \end{align}
    The tier $\sum_j(n_j+m_j)$ of an ADO thus corresponds to the order of the system-pseudomode correlations it encodes, which motivates the triangular truncation of Sec.~\ref{sec: HEOM}.

    Furthermore, we note that the relations in Eqs.~\eqref{eq: subst rel 1} and~\eqref{eq: subst rel 2} require neither hermiticity, positivity, nor normalization of $X$, so that the same relations carry over without modification to the unnormalized conditional states and their parameter derivatives (Appendices~\ref{app: Homodyne detection} and~\ref{app: Photodetection}), and to the two-sided operator $\bar{\rho}_{SC}$ entering the ultimate QFI.
    Analogous application to the deformed master Eq.~\eqref{eq: deformed master equation} thus immediately leads to the deformed HEOM in Eq.~\eqref{eq: deformed HEOM}.

\section{Sensitivity hierarchy for homodyne detection}
\label{app: Homodyne detection}
    Here, we derive the cHEOM in Eq.~\eqref{eq: conditioned hierarchy homodyne} and the sensitivity hierarchy in Eq.~\eqref{eq: tau evolution homodyne} for homodyne detection.
    The starting point is the full pseudomode master equation in Eq.~\eqref{eq: pseudomode master equation}, which we seek to unravel to access the individual quantum trajectories. To account for finite detection efficiencies $\eta_j$, we split each dissipator in Eq.~\eqref{eq: pseudomode master equation} into a monitored and an unmonitored part according to ${\kappa_j \mathcal{D}[a_j] = (1-\eta_j)\kappa_j \mathcal{D}[a_j] + \eta_j \kappa_j\mathcal{D}[a_j e^{-i\Phi_j}]}$ and unravel only the last term by homodyne detection.
    The unnormalized conditional state $\tilde{\rho}_{SC}^{(c)}$ then obeys the linear stochastic master equation (SME)~\cite{WisemanMilburn}
    \begin{equation}
        \begin{aligned}
            \d\tilde\rho_{SC}^{(c)}&=\mathcal{L}_{SC}\tilde\rho_{SC}^{(c)}\,\d t\\
        &+\!\sum_{j=1}^M\!\sqrt{\eta_j\kappa_j}\big(a_j\tilde\rho_{SC}^{(c)}e^{-i\Phi_j}+\tilde\rho_{SC}^{(c)}a_j^\dagger e^{i\Phi_j}\big)\d Y_{t,j},
        \end{aligned}
    \end{equation}
    where $\mathcal{L}_{SC}$ denotes the Liouvillian superoperator of Eq.~\eqref{eq: pseudomode master equation} and $\d Y_{t,j}$ the measured homodyne currents at the detectors during the time interval $[t,t+\d t)$.
    We can now apply the map established in Eqs.~\eqref{eq: subst rel 1} and~\eqref{eq: subst rel 2} term by term (and dropping the label $^{(c)}$ for the conditional state for brevity), yielding
    \begin{equation}
        \label{eq: unnormalized state hierarchy}
        \begin{aligned}
            \d\tilde{\rho}^{(\vec{n}, \vec{m})} &= \mathcal{U}\tilde{\rho}^{(\vec{n}, \vec{m})}\d t 
            + \sum_{j=1}^M \frac{\sqrt{\eta_j \kappa_j}}{ig_j}\Big(\tilde{\rho}^{(\vec{n}+\vec{e}_j, \vec{m})} e^{-i\Phi_j}\\
            &\hspace{10pt}- \tilde{\rho}^{(\vec{n}, \vec{m}+ \vec{e}_j)} e^{i\Phi_j}\Big)\d Y_{t,j} \;,
        \end{aligned}
    \end{equation}
    with the unconditional HEOM superoperator $\mathcal{U}$ from Eq.~\eqref{eq: general HEOM form}. 
    For the sensitivity hierarchy, we require the derivative with respect to the parameter $\lambda$ of the unnormalized conditional state hierarchy $\tilde{D}^{(\vec{n}, \vec{m})} \equiv\partial_\lambda \tilde{\rho}^{(\vec{n}, \vec{m})}$. Assuming that only the system Hamiltonian depends on $\lambda$ immediately results in
    \begin{equation}
    \label{eq: unnormalized state derivative hierarchy}
        \begin{aligned}
            \d\tilde{D}^{(\vec{n}, \vec{m})}\! &= \mathcal{U}\tilde{D}^{(\vec{n}, \vec{m})}\d t -i[\partial_\lambda H_S, \tilde{\rho}^{(\vec{n}, \vec{m})}]\d t\\
            &\hspace{-10pt}+\! \sum_{j=1}^M \!\frac{\sqrt{\eta_j \kappa_j}}{ig_j}\Big(\tilde{D}^{(\vec{n}+\vec{e}_j, \vec{m})} e^{-i\Phi_j}
            \!- \tilde{D}^{(\vec{n}, \vec{m}+ \vec{e}_j)} e^{i\Phi_j}\Big)\d Y_{t,j}.
        \end{aligned}
    \end{equation}
    The following can be readily extended to the more general case where $\lambda$ also enters the pseudomode parameters, which would simply change the additional term $-i[\partial_\lambda H_S, \tilde{\rho}^{(\vec{n}, \vec{m})}]\d t$.
    Both the normalized state hierarchy $\rho^{(\vec{n}, \vec{m})} = \tilde{\rho}^{(\vec{n}, \vec{m})}/p_\text{traj}$ and the sensitivity hierarchy $\tau^{(\vec{n}, \vec{m})} = \tilde{D}^{(\vec{n}, \vec{m})}/p_\text{traj}$ now follow from Eqs.~\eqref{eq: unnormalized state hierarchy} and~\eqref{eq: unnormalized state derivative hierarchy} by applying the Itô chain rule to the quotients, respectively. 
    To this end, one requires the probability of the trajectory $p_\text{traj} = \Tr_S[\tilde{\rho}^{(\vec{0},\vec{0})}]$, which evolves as
    \begin{align}
        \d p_\text{traj} = p_\text{traj} \sum_{j=1}^M \sqrt{\eta_j \kappa_j}\langle X_{\Phi_j}\rangle \d Y_{t,j} \;,
    \end{align}
    where ${\d Y_{t,j} = \d W_j + \sqrt{\eta_j\kappa_j}\langle X_{\Phi_j}\rangle \d t}$ with the independent Wiener increments $\d W_j$, and $\langle X_{\Phi_j}\rangle$ from Eq.~\eqref{eq: quadrature operator from HEOM}.
    This finally yields the cHEOM in Eq.~\eqref{eq: conditioned hierarchy homodyne} and the sensitivity hierarchy in Eq.~\eqref{eq: tau evolution homodyne} for inefficient homodyne detection.

\section{Sensitivity hierarchy for photodetection}
\label{app: Photodetection}
    Analogous to Appendix~\ref{app: Homodyne detection}, we derive here the cHEOM and sensitivity hierarchy for inefficient photodetection. 
    In contrast to homodyne detection, for photodetection, the conditional state of the system evolves deterministically between detection events, and collapses when a photon is detected.

    \begin{figure*}[!ht]
        \centering
        \includegraphics{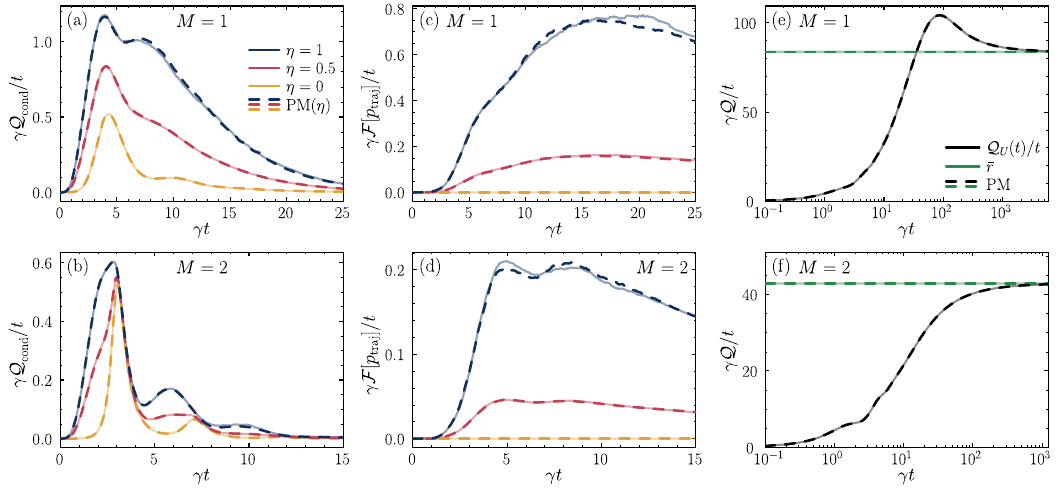}
        \caption{\textbf{Benchmark of the unraveling and ultimate QFI in the HEOM framework}. (a)-(d) The two components ${\mathcal{Q}_\text{cond} = \sum_\text{traj} p_\text{traj}\mathcal{Q}[\rho_S^{(c)}]}$ [panels (a), (b)] and $\mathcal{F}[p_\text{traj}]$ [panels (c), (d)] of the unraveling QFI of Eq.~\eqref{eq: unraveling QFI definition} calculated via the HEOM approach (solid) and benchmarked against the Markovian pseudomode embedding (PM, dashed) for a single qubit with one ($M=1$) and two ($M=2$) pseudomodes, respectively. The output is measured via homodyne detection with detection efficiencies $\eta\in\{0,1/2,1\}$ (indicated by color) and each component is rescaled with time. Parameters: $\omega_\text{at}=4\Delta_1 = 20\Delta_2 = 2\kappa = 2\gamma$, time step $\gamma dt = 10^{-5}$, $10^4$ trajectories, truncations $k_\text{max} = N_\text{max} = 4$. 
        (e),(f) The time-rescaled ultimate QFI $\mathcal{Q}_U(t)/t$ (black) for the non-Markovian BTC coupled to (e) $M=1$ and (f) $M=2$ pseudomodes for $N=4$, calculated via the deformed HEOM in Eq.~\eqref{eq: deformed HEOM} (solid) and the deformed pseudomode embedding master equation from Eq.~\eqref{eq: deformed master equation} (dashed). Additionally, the corresponding asymptotic rate $\bar{r}$ (green) of the ultimate QFI from Eq.~\eqref{eq: ultimate QFI rate}, calculated via the dominant eigenvalues of the deformed HEOM and joint pseudomode embedding generators, is displayed.
        Parameters: $\Omega=4\Delta_1 = 20\Delta_2=2\kappa=2\gamma$, truncation $k_\text{max}=15 \;(19)$ and $N_\text{max} = 14 \;(16)$ for $M=1 \;(2)$.}
        \label{fig: Benchmark}
    \end{figure*}

    As in Appendix~\ref{app: Homodyne detection}, we first split the dissipators in Eq.~\eqref{eq: pseudomode master equation} into an undetected and a detected part, which is then unraveled. 
    The unnormalized conditional state $\tilde{\rho}_{SC}^{(c)}$ then evolves according to the SME~\cite{WisemanMilburn}
    \begin{equation}
        \begin{aligned}
            \d\tilde{\rho}_{SC}^{(c)} = &\Big(\mathcal{L}_{SC} - \sum_{j=1}^M \eta_j \mathcal{J}_j\Big)\tilde{\rho}_{SC}^{(c)}\d t \\
            &+ \sum_{j=1}^M \Big(\eta_j \mathcal{J}_j \tilde{\rho}_{SC}^{(c)} - \tilde{\rho}_{SC}^{(c)}\Big)\d N_j \;,
        \end{aligned}
    \end{equation}
    with the Poisson increments $\d N_j\in\{0,1\}$ satisfying $\d N_i \d N_j = \delta_{ij}\d N_j$, the Lindblad generator $\mathcal{L}_{SC}$ from Eq.~\eqref{eq: pseudomode master equation} and the superoperator $\mathcal{J}_jX=\kappa_j a_j X a_j^\dagger$. 
    Applying the substitution relations in Eqs.~\eqref{eq: subst rel 1} and~\eqref{eq: subst rel 2} directly yields $(\mathcal{J}_jX)^{(\vec{n}, \vec{m})}= X^{(\vec{n}+\vec{e}_j, \vec{m}+\vec{e}_j)} \kappa_j/g_j^2$, and therefore the unnormalized state hierarchy
    \begin{equation}
        \begin{aligned}
            \d\tilde{\rho}^{(\vec{n}, \vec{m})} &= \Big(\mathcal{U}\tilde{\rho}^{(\vec{n}, \vec{m})} - \sum_{j=1}^M\frac{\eta_j \kappa_j}{g_j^2} \tilde{\rho}^{(\vec{n}+\vec{e}_j, \vec{m}+\vec{e}_j)}\Big)\d t \\
            &+ \sum_{j=1}^M \Big(\frac{\eta_j \kappa_j}{g_j^2} \tilde{\rho}^{(\vec{n}+\vec{e}_j, \vec{m}+\vec{e}_j)}  - \tilde{\rho}^{(\vec{n}, \vec{m})}\Big)\d N_j \;.
        \end{aligned}
    \end{equation}
    Analogous to Eqs.~\eqref{eq: unnormalized state hierarchy} and~\eqref{eq: unnormalized state derivative hierarchy}, one finds a similar expression for the unnormalized state derivative hierarchy $\tilde{D}^{(\vec{n}, \vec{m})}$ which contains an additional term $-i[\partial_\lambda H_S , \tilde{\rho}^{(\vec{n}, \vec{m})}]\d t$.
    The probability of a trajectory $p_\text{traj} = \Tr_S[\tilde{\rho}^{(\vec{0}, \vec{0})}]$ evolves according to
    \begin{align}
        \d p_\text{traj} = p_\text{traj}\bigg(\sum_{j=1}^M (\eta_j \Lambda_j-1)\d N_j -\sum_{j=1}^M \eta_j \Lambda_j \d t\bigg) \;,
    \end{align}
    with emission rate ${\Lambda_j = \kappa_j \Tr_S[\rho^{(\vec{e}_j, \vec{e}_j)}]/g_j^2 = \kappa_j \langle a_j^\dagger a_j\rangle}$ of pseudomode $j$.
    This finally leads to the cHEOM for photodetection
    \begin{equation}
        \label{eq: normalized state hierarchy photod}
        \begin{aligned}
            \d\rho^{(\vec{n}, \vec{m})} &= \mathcal{U}\rho^{(\vec{n}, \vec{m})}\d t \\
            &- \sum_{j=1}^M \eta_j \Big(\frac{ \kappa_j}{g_j^2} \rho^{(\vec{n} + \vec{e}_j, \vec{m} + \vec{e}_j)} -  \Lambda_j\rho^{(\vec{n}, \vec{m})}\Big)\d t \\
            &+ \sum_{j=1}^M\Big( \frac{\kappa_j}{g_j^2 \Lambda_j}\rho^{(\vec{n} + \vec{e}_j, \vec{m} + \vec{e}_j)} - \rho^{(\vec{n}, \vec{m})}\Big) \d N_j \;,
        \end{aligned}
    \end{equation}
    and the corresponding sensitivity hierarchy
    \begin{equation}
        \label{eq: tau hierarchy photod}
        \begin{aligned}
            \d\tau^{(\vec{n}, \vec{m})} &= \mathcal{U}\tau^{(\vec{n}, \vec{m})}dt  -i[\partial_\lambda H_S,  \rho^{(\vec{n}, \vec{m})}]\d t\\
            &- \sum_{j=1}^M \eta_j \Big(\frac{ \kappa_j}{g_j^2} \tau^{(\vec{n} + \vec{e}_j, \vec{m} + \vec{e}_j)} -  \Lambda_j\tau^{(\vec{n}, \vec{m})}\Big)\d t \\
            &+ \sum_{j=1}^M\Big( \frac{\kappa_j}{g_j^2 \Lambda_j}\tau^{(\vec{n} + \vec{e}_j, \vec{m} + \vec{e}_j)} - \tau^{(\vec{n}, \vec{m})}\Big) \d N_j \;.
        \end{aligned}
    \end{equation}
    When a photon is detected in channel $j$, the full hierarchy is thus shifted down by one tier in both $\vec{n}$ and $\vec{m}$ along direction $j$, reflecting the action of $a_j$ from the left and $a_j^\dagger$ from the right on the joint state. 
    As for homodyne detection, Eqs.~\eqref{eq: normalized state hierarchy photod} and~\eqref{eq: tau hierarchy photod} differ only by the additional source term $-i[\partial_\lambda H_S,  \rho^{(\vec{n}, \vec{m})}]\d t$. The unraveling QFI then follows from the roots of the respective hierarchies and Eq.~\eqref{eq: FI and d_rho from tau}.

\section{Benchmarking the formalism}
\label{app: Benchmark}
    In this Appendix, we benchmark the HEOM formalism for calculating both the unraveling and ultimate QFI against the Markovian pseudomode embedding.

    \subsection{Unraveling QFI}
    \label{app: benchmark unraveling QFI}
        For benchmarking the unraveling QFI $\tilde{\mathcal{Q}}_{\mathcal{R},\eta}$, we consider a qubit with $H_S = \omega_\text{at}\sigma_z/2$ and $L=\sigma_-$ which is coupled to a structured environment, as discussed in Sec.~\ref{sec: single body}.
        We thus seek to estimate the qubit frequency $\omega_\text{at}$. 
        The pseudomodes are detuned asymmetrically, $\omega_1 = \omega_\text{at}- \Delta_1$ for a single-pseudomode environment and additionally $\omega_2 = \omega_\text{at} + \Delta_2$ to cover the multimode case. For the sake of simplicity, we consider equal decay rates $\kappa_1=\kappa_2=\kappa$ and equal Lorentzian peak heights $\gamma=4G_j/\kappa$. 
        We individually compare both components of the unraveling QFI in Eq.~\eqref{eq: unraveling QFI definition}, namely the classical FI of the measurement record $\mathcal{F}[p_\text{traj}]$ and the trajectory-averaged QFI of the final strong measurement $\mathcal{Q}_\text{cond} = \sum_\text{traj} p_\text{traj}\mathcal{Q}[\rho_S^{(c)}]$, exemplarily for homodyne detection.
        For the pseudomode embedding [Eq.~\eqref{eq: pseudomode master equation}] used to benchmark the HEOM approach, we propagate the combined system-pseudomode operators $\rho_{SC}$ and $\tau_{SC}$ in the joint Hilbert space, and subsequently trace out the pseudomodes as discussed in Sec.~\ref{sec: HEOM sensing unraveling QFI}. 
        
        The results are displayed in Fig.~\ref{fig: Benchmark}(a)-(d). 
        Across all considered detection efficiencies $\eta_j=\eta$ and for both the single- and multimode environments, the two approaches agree. For the unmonitored case $\eta=0$ [yellow in Fig.~\ref{fig: Benchmark}(a)-(d)], the evolution is deterministic, and the results coincide exactly. 
        For $\eta>0$, small deviations can be attributed to a finite number of simulated trajectories, which have been independently sampled for the approaches.

    \subsection{Ultimate QFI}
        To benchmark the ultimate QFI, we consider the non-Markovian BTC model introduced in Sec.~\ref{sec: many-body} with $H_S=\Omega S_x$ and $L=S_-$ in order to find a constant asymptotic rate of the ultimate QFI ${\mathcal{Q}_U/t \xrightarrow{\gamma t\gg1} \bar{r}>0}$ [see Eq.~\eqref{eq: ultimate QFI rate}].
        We choose the same configuration of the pseudomodes as in the benchmark of the unraveling QFI in Appendix~\ref{app: benchmark unraveling QFI} and compute $\mathcal{Q}_U(t)$ from Eq.~\eqref{eq: general form ultimate QFI} with $\Theta=\Tr_S[\bar{\rho}^{(\vec{0}, \vec{0})}]$ via the deformed HEOM in Eq.~\eqref{eq: deformed HEOM} and compare it to the corresponding result obtained via the deformed pseudomode master equation in Eq.~\eqref{eq: deformed master equation}.
        Additionally, we determine the asymptotic ultimate QFI rate $\bar{r}$ via Eq.~\eqref{eq: ultimate QFI rate} from the eigenvalue with the largest real part of the deformed HEOM generator and compare it to that of the deformed pseudomode Liouvillian of Eq.~\eqref{eq: deformed master equation}.
        
        As shown in Fig.~\ref{fig: Benchmark}(e),(f) (for one and two pseudomodes, respectively), the two approaches agree to numerical precision, and $\mathcal{Q}_U/t$ approaches $\bar{r}$ for long times with corrections $\sim1/t$ from the $O(1)$ term in $\mathcal{Q}_U\sim\bar{r}t + O(1)$.

\section{Comparison of the HEOM and pseudomode approach}
\label{app: comparison approaches}
    In this appendix, we compare the HEOM and pseudomode embedding approach for calculating the non-Markovian unraveling QFI $\tilde{\mathcal{Q}}$ in Eq.~\eqref{eq: unraveling QFI definition} and the ultimate QFI $\mathcal{Q}_U$ in Eq.~\eqref{eq: general form ultimate QFI}
    in terms of the required computational resources. 
    We first give a rough estimate for the computational advantage of the HEOM over the pseudomodes, before discussing the measured required resources for the non-Markovian many-body system investigated in Sec.~\ref{sec: many-body}.

    \begin{figure*}
        \centering
        \includegraphics{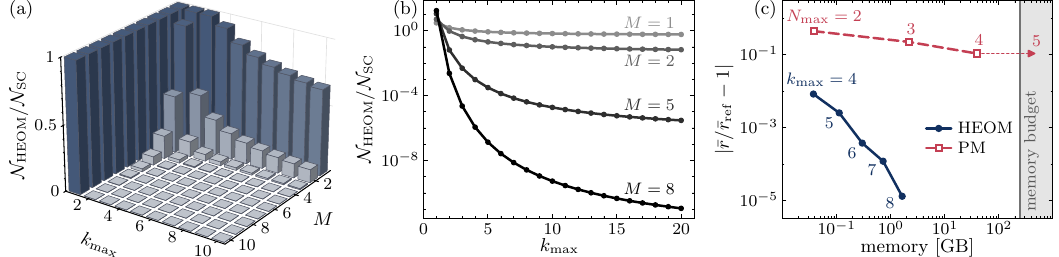}
        \caption{\textbf{Computational advantage of the HEOM}. (a),(b) The ratio $\mathcal{N}_\text{HEOM}/\mathcal{N}_{SC}$ from Eqs.~\eqref{eq: number of entries pseudomode} and~\eqref{eq: N_HEOM} as a function of the number of pseudomodes $M$ and the truncation depth $k_\text{max}$. Bars are clipped at $\mathcal{N}_\text{HEOM}/\mathcal{N}_{SC}=1$ for visibility (see App.~\ref{eq: Estimated advantage HEOm}). (c) The relative deviation of the ultimate QFI rate $\bar{r}$ [Eq.~\eqref{eq: ultimate QFI rate}], computed via the deformed pseudomode (red) and HEOM (blue) generators (Eqs.~\eqref{eq: deformed master equation} and~\eqref{eq: deformed HEOM}, respectively) with respect to the reference rate $\bar{r}_\text{ref}$ while iteratively increasing the truncation depth. For each truncation depth, we show the required memory and the achieved deviation from the reference.
        The considered system is the collectively driven spin-$1/2$ system introduced in Sec.~\ref{sec: many-body} with $N=2$, parameters $\Omega/2=\kappa=\gamma$, the symmetrically detuned five-pseudomode environment discussed in Sec.~\ref{sec: BTC} and App.~\ref{app: memory tuning many body} with weights $G_j$ in Eq.~\eqref{eq: pseudomode weights 5 modes}. The reference rate $\bar{r}_\text{ref}$ is computed via the HEOM with $k_\text{ref} = 9$.}
        \label{fig: HEOM vs PM}
    \end{figure*}
    
    \subsection{Estimated advantage of the HEOM}
    \label{eq: Estimated advantage HEOm}
        As a figure of merit for comparing the approaches, we first consider the number of scalar entries that must be updated at each time step in the two approaches, since it is directly related to the required memory and runtime.
        For the pseudomode embedding, both the combined-system sensitivity operator $\tau_{SC}$ and the normalized conditional joint state $\rho_{SC}$ are propagated. Both are operators on the combined Hilbert space of system and pseudomodes $\mathcal{H}_{SC}=\mathcal{H}_S \otimes \mathcal{H}_C$ with dimension ${\dim\mathcal{H}_{SC}= N_\text{max}^M \times \dim\mathcal{H}_S}$ for $M$ pseudomodes, each with a fixed pseudomode truncation depth $N_\text{max}$. For the general case of finite detection efficiencies $\exists j : \eta_j<1$, one cannot propagate pure states such that $\tau_{SC}$ and $\rho_{SC}$ result in a total of 
        \begin{align}
        \label{eq: number of entries pseudomode}
            \mathcal{N}_{SC} = 2(N_\text{max}^M \dim \mathcal{H}_S)^2
        \end{align}
        entries.
    
        For the HEOM approach, the sensitivity hierarchy $\tau^{(\vec{n}, \vec{m})}$ and the hierarchy for the conditional state $\rho^{(\vec{n}, \vec{m})}$ are propagated. For $M$ pseudomodes and a triangular hierarchy truncation depth $k_\text{max}$, each hierarchy has a total of $K$ elements, with the combinatorial factor $K$ in Eq.~\eqref{eq: number ADO states}.
        Each hierarchy element is defined on the system Hilbert space $\mathcal{H}_S$, such that a total of 
        \begin{align}
        \label{eq: N_HEOM}
            \mathcal{N}_\text{HEOM} = 2 K (\dim \mathcal{H}_S)^2
        \end{align}
        entries are carried for each step.
    
        To compare the approaches, we adapt the argument presented in Ref.~\cite{SpectralTheoryDebecker}. 
        In particular, this amounts to assuming equal truncation depths $N_\text{max}=k_\text{max}$, which is justified since, according to Eq.~\eqref{eq: connection ADOs PM}, at least equal truncation of the HEOM and the pseudomode Fock spaces are required to be able to compute the same order of correlations.
        The ratio $\mathcal{N}_\text{HEOM}/\mathcal{N}_{SC}$ is visualized in Fig.~\ref{fig: HEOM vs PM}(a) and (b) as a function of the truncation depth $k_\text{max} = N_\text{max}$ and the number of pseudomodes $M$, revealing a significant scaling advantage of the HEOM over the pseudomode embedding $\mathcal{N}_\text{HEOM}/\mathcal{N}_{SC}\ll1$.
        While this advantage is most pronounced for multiple pseudomodes ($M>1$), even an environment composed of a single pseudomode requires storing only about half as many elements in the HEOM approach compared to the pseudomode implementation when considering intermediate truncation depths.
        Only for $k_\text{max}=1$, the pseudomode approach is more efficient than the HEOM [bars in Fig.~\ref{fig: HEOM vs PM}(a) clipped at $\mathcal{N}_\text{HEOM}/\mathcal{N}_{SC} =1$]. However, since this corresponds to keeping only the vacuum state in each pseudomode Fock space, this carries no practical relevance.
    
        For the ultimate QFI in Eq.~\eqref{eq: general form ultimate QFI}, a single deformed object is propagated in each approach, governed by the deformed pseudomode master equation in Eq.~\eqref{eq: deformed master equation} and the deformed HEOM in Eq.~\eqref{eq: deformed HEOM}, respectively. 
        Accordingly, we compare the dimension of the respective deformed generators. 
        For the pseudomode embedding, one finds $\dim\mathcal{L}_{SC} = (\dim\mathcal{H}_S)^2 N_\text{max}^{2M}$, while the HEOM yields $\dim\mathcal{L}_\text{HEOM} = K (\dim\mathcal{H}_S)^2$, such that
        \begin{align}
        \label{eq: N_SC}
            \frac{\dim\mathcal{L}_{SC}}{\dim\mathcal{L}_\text{HEOM}} = \frac{\mathcal{N}_{SC}}{\mathcal{N}_\text{HEOM}} \;.
        \end{align}
        Here, we again assumed equal truncation depths $k_\text{max} = N_\text{max}$ analogous to the discussion for the unraveling QFI.
        The striking advantage of the HEOM over the pseudomode embedding found for computing the non-Markovian unraveling QFI thus carries over to the ultimate QFI directly.
        This clearly places the HEOM as the computationally significantly more favorable approach for continuous sensing of non-Markovian open quantum systems.

    \subsection{Example of the HEOM advantage}
        To further illustrate the computational advantage of the HEOM implementation over the pseudomode embedding, we consider the collectively driven spin ensemble governed by $H_S=\Omega S_x$ and investigated in Sec.~\ref{sec: many-body}, which interacts with a structured environment with $L=S_-$. 
        As discussed in Sec.~\ref{sec: BTC}, the environment is described by a set of five pseudomodes, which are symmetrically detuned around the system frequency (see also Appendix~\ref{app: tuning memory multiple Bohrs}).
        Following Sec.~\ref{sec: Memory-enhancement in many-body systems}, we are interested in computing the ultimate QFI rate $\bar{r}$ defined in Eq.~\eqref{eq: ultimate QFI rate}, while comparing the required computational resources of the HEOM and pseudomode approach.
        In both approaches, $\bar{r}$ is evaluated by finite differences of the dominant eigenvalue of the corresponding deformed generator (either the deformed pseudomode generator in Eq.~\eqref{eq: deformed master equation} or the deformed HEOM generator in Eq.~\eqref{eq: deformed HEOM}).
        We iteratively increase the truncation depth ($N_\text{max}$ for the pseudomodes and $k_\text{max}$ for the HEOM), while monitoring the relative error of the resulting rate to a reference rate $\abs{\bar{r}/\bar{r}_\text{ref}-1}$. 
        Here, the reference rate is computed via the HEOM for a truncation depth $k_\text{ref}$ and determined iteratively by a maximum relative change to the previous depth of at most $10^{-4}$.

        In Fig.~\ref{fig: HEOM vs PM}(c) we show the required memory for computing $\bar{r}$ for a given truncation depth via both approaches, together with the corresponding achieved error with respect to the reference rate.
        Within the HEOM framework (blue), we find that the ultimate QFI rate converges to the reference rate for intermediate truncation depths, while requiring at most around $ 2$ GB of memory.
        For the pseudomode embedding (red), the upper memory bound set by the used hardware of $256$ GB is already exceeded for small truncation depths $N_\text{max}>4$, while only reaching a relative error to the reference rate of $\approx10\%$.
        This underlines the computational advantage gained by employing the HEOM formalism.

\section{Influence of the pseudomodes}
\label{app: role of the QFI terms}
    The goal of this Appendix is to give an intuitive picture for the dynamics of the non-Markovian unraveling QFI $\tilde{\mathcal{Q}}$ in Eq.~\eqref{eq: unraveling QFI definition} and the roles of its components.
    To this end, we consider the simple example of an undriven qubit introduced in Sec.~\ref{sec: single body} with $H_S=\omega_\text{at}\sigma_z/2$ and $L=\sigma_-$. 
    We first discuss some general properties of the dynamics before turning to the discussion of the unraveling QFI.

    \subsection{Single-excitation dynamics}
    \label{app: single excitation dynamics}
        We immediately notice that for the given setup, the system-pseudomode Hamiltonian in Eq.~\eqref{eq: pseudomode embedding Hamiltonian} conserves the total number of excitations $N=\sigma_+\sigma_- + \sum_j a_j^\dagger a_j$. 
        For the sake of simplicity, we consider a single pseudomode initialized in the vacuum state with the qubit initially in the excited state, $\ket{e,0}$. While this single excitation is conserved in the unitary evolution, the pseudomode dissipator maps the single-excitation sector onto $\ket{g,0}$ without generating coherences between the sectors, such that the joint state remains block-diagonal
        \begin{align}
            \rho_{SC}(t) = |\tilde{\psi}(t)\rangle\langle\tilde{\psi}(t)| + \big(1-\langle\tilde{\psi(t)}|\tilde{\psi(t)}\rangle\big) |g,0\rangle \langle g,0|\;,
        \end{align}
        with $|\tilde{\psi}(t)\rangle = e^{-iH_\text{eff}t} \ket{e,0}$ and $H_\text{eff} = H_{SC} -i\kappa a^\dagger a/2$. In the single-excitation subspace, this effective Hamiltonian thus takes the form 
        \begin{align}
        \label{eq: effective Hamiltonian single pm}
            H_\text{eff} = \frac{\omega_\text{at}}{2} \mathbb{I}_2 + 
            \begin{pmatrix}
                0 & g \\
                g & -\Delta - i\kappa/2 
            \end{pmatrix} \;,
        \end{align}
        with detuning $\Delta=\omega_\text{at} - \omega_1$, which we assume to vanish in the following $\Delta=0$ (the pseudomode is resonant with the system as in Sec.~\ref{sec: single pseudomode}).
        After separating the global phase $\omega_\text{at}$ from the evolution, the relevant dynamics are then captured by the eigenvalues of the second matrix ${\mu_\pm = -i\kappa/4 \pm \sqrt{g^2 - \kappa^2/16}}$.
        For $\kappa<4g$, the qubit and the pseudomodes thus coherently exchange excitations at the vacuum Rabi frequency $\Omega_R =2\sqrt{g^2 - \kappa^2/16}$ in Eq.~\eqref{eq: vacuum rabi freq}, damped with a rate $\sim\kappa$.
        Inserting $g(\kappa) = \sqrt{\gamma\kappa}/2$ from Eq.~\eqref{eq: g(k) single mode} into $\kappa<4g$ leads to the  condition $\gamma/\kappa>1/4$, coinciding with the onset of information backflow $\mathcal{N}_\text{BLP}>0$ between the qubit and the pseudomode in Fig.~\ref{fig: peak vs memory M1}(b).

        For two pseudomodes, detuned symmetrically around the qubit frequency $\omega_{1,2} = \omega_\text{at} \mp \Delta$ and equal $g,\kappa$ as discussed in Sec.~\ref{sec: multiple pseudomodes}, we introduce the symmetric (bright, $+$) and antisymmetric (dark, $-$) modes ${a_\pm=(a_1\pm a_2)/\sqrt{2}}$.
        The interaction Hamiltonian between the system and the pseudomodes then reads ${H_\text{int} = \sqrt{2}g\sigma_-a_+^\dagger + \text{h.c.}}$, such that the system only couples to the bright mode $a_+$.
        However, the free pseudomode Hamiltonian $H_C=(\omega_\text{at}-\Delta)a_1^\dagger a_1 + (\omega_\text{at} + \Delta)a_2^\dagger a_2$ transforms as
        \begin{align}
            H_C=\omega_\text{at}(a_+^\dagger a_+ + a_-^\dagger a_-) - \Delta(a_+^\dagger a_- + \text{h.c.}) \;,
        \end{align}
        such that the dark mode is populated exclusively via the bright mode at a rate set by the detuning $\Delta$. The dissipators remain structurally identical $\kappa(\mathcal{D}[a_1] + \mathcal{D}[a_2]) =  \kappa(\mathcal{D}[a_+] + \mathcal{D}[a_-])$.

    \subsection{Unraveling QFI dynamics}
        \begin{figure}
            \centering
            \includegraphics{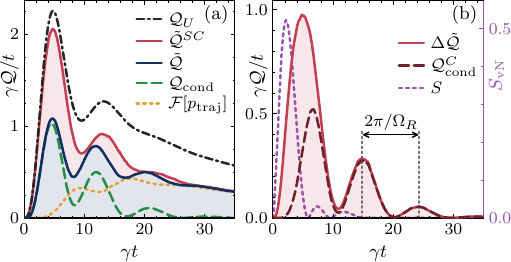}
            \caption{\textbf{Structure of the non-Markovian unraveling QFI}. (a) Hierarchy of the QFIs [cf. Eq.~\eqref{eq: hierarchy of the unraveling QFIs with SC}] for monitoring a qubit with a resonant pseudomode with homodyne detection with $\eta=1$, sensing the qubit frequency $\omega_\text{at}$.
            Additionally, the components of the non-Markovian unraveling QFI $\tilde{\mathcal{Q}}$, namely $\mathcal{Q}_\text{cond}$ (green dashed) and $\mathcal{F}[p_\text{traj}]$ (yellow dotted) are displayed.
            The metrological gain from monitoring the non-Markovian system is shaded blue, while the information lost by not measuring the pseudomode state $\Delta\tilde{\mathcal{Q}}$ in Eq.~\eqref{eq: definition DeltaQ} is shaded red. 
            (b) $\Delta\tilde{\mathcal{Q}}$ (bright red) from Eq.~\eqref{eq: definition DeltaQ} together with the QFI of the reduced pseudomode state $\mathcal{Q}^C_\text{cond}$ (dark red), and the qubit-pseudomode entanglement entropy $S_\text{vN}$ (right axis, purple). $\Delta\tilde{\mathcal{Q}}$ is oscillating with the vacuum Rabi frequency from App.~\ref{app: single excitation dynamics}.
            The parameters are fixed as $\omega_\text{at} = \omega_1=4\kappa= 2\gamma$ with homodyne angle $\Phi=0$, averaging over $10^4$ trajectories with a timestep of $dt=10^{-5}/\gamma$ and pseudomode truncation depth $N_\text{max}=4$.
            }
            \label{fig: Role QFIs Multimode}
        \end{figure}
        We investigate the non-Markovian unraveling QFI $\tilde{\mathcal{Q}}$ defined in Eq.~\eqref{eq: unraveling QFI definition} and its components $\mathcal{F}[p_\text{traj}]$ and $\mathcal{Q}_\text{cond} = \sum_\text{traj} p_\text{traj} \mathcal{Q}[\rho_S^{(c)}]$. 
        As laid out in Secs.~\ref{sec: parameter estimation theory} and \ref{sec: HEOM sensing unraveling QFI}, $\tilde{\mathcal{Q}}$ can be calculated via the Markovian Kraus-operator formalism introduced in Ref.~\cite{Albarelli}, applied to the combined Markovian system of qubit and pseudomodes and subsequently tracing out the pseudomode degrees of freedom from the joint sensitivity operator $\tau=\Tr_C[\tau_{SC}]$.
        However, if the pseudomodes are not traced out, $\tau_{SC}$ yields the unraveling QFI of the joint embedded system
        \begin{align}
        \label{eq: unraveling QFI system and pseudomodes}
            \tilde{Q}^{SC}_{\mathcal{R},\eta} = \mathcal{F}[p_\text{traj}] + \sum_\text{traj} p_\text{traj} \mathcal{Q}[\rho_{SC}^{(c)}]\;,
        \end{align}
        which has the same measurement record as $\tilde{\mathcal{Q}}$, but describes final strong measurements on the combined system-pseudomode state instead of only the system.
        Although this QFI has little practical relevance since the pseudomodes are only an auxiliary mathematical construct or, in platforms where they correspond to physical modes (see Sec.~\ref{sec: cHEOM}), typically only accessible through their output field, it can nevertheless provide insight into how the memory effects generated by the pseudomodes influence the non-Markovian unraveling QFI, which we study next.

        By construction, $\tilde{Q}^{SC}_{\mathcal{R},\eta}$ is bounded from above by the ultimate QFI $\mathcal{Q}_U$ introduced in Eq.~\eqref{eq: general form ultimate QFI}. Using the monotonicity of the QFI under CPTP maps (in particular, here the partial trace over the pseudomode degrees of freedom), the non-Markovian unraveling QFI $\tilde{\mathcal{Q}}_{\mathcal{R},\eta}$ constitutes a lower bound, such that the hierarchy of the QFIs in Eq.~\eqref{eq: hierarchy of the unraveling QFIs without SC} can be extended as
        \begin{align}
        \label{eq: hierarchy of the unraveling QFIs with SC}
            \mathcal{Q}[\rho_S]\le \tilde{\mathcal{Q}}_{\mathcal{R},\eta} \le \tilde{\mathcal{Q}}^{SC}_{\mathcal{R},\eta}\le \mathcal{Q}_U \;.
        \end{align}
        
        We exemplarily consider a qubit coupled to a single resonant pseudomode (Sec.~\ref{sec: single pseudomode} and Appendix~\ref{app: single excitation dynamics}) and visualize each QFI from Eq.~\eqref{eq: hierarchy of the unraveling QFIs with SC} in Fig.~\ref{fig: Role QFIs Multimode}(a) for homodyne detection with $\Phi=0$ and perfect detection efficiency $\eta=1$.
        For this specific setup with initial state $\ket{e,0}$, the unconditional QFI vanishes $\mathcal{Q}[\rho_S(t)] = 0 \; \forall t$, such that every non-zero contribution is a pure gain from continuous monitoring, marked (blue shaded area) for the non-Markovian unraveling QFI $\tilde{\mathcal{Q}}$ (solid blue).
        We now turn to the two contributions of the non-Markovian unraveling QFI in Fig.~\ref{fig: Role QFIs Multimode}(a), namely the QFI of the conditional system state ${\mathcal{Q}_\text{cond} = \sum_\text{traj}p_\text{traj} \mathcal{Q}[\rho_S^{(c)}]}$ (green dashed) and the classical Fisher information of the measurement record $\mathcal{F}[p_\text{traj}]$ (yellow dotted). 
        For short times, $\mathcal{Q}_\text{cond}$ is the dominant contribution due to a limited number of emissions in the measurement record.
        For later times, the system's excitation has been dissipated into the residual environment, leading to a decrease of $\mathcal{Q}_\text{cond}$, which is additionally intensified by the rescaling with the measurement time $t$, such that $\mathcal{Q}_\text{cond}/t \xrightarrow{\gamma t \gg 1} 0$, leaving $\mathcal{F}[p_\text{traj}]$ as the dominant contribution.

        Additionally, we can investigate the information rendered inaccessible by restricting to a strong measurement only on the reduced system state $\rho_S^{(c)}$ instead of the combined state of system and pseudomodes $\rho_{SC}^{(c)}$.
        This is quantified by the difference of the unraveling QFIs $\tilde{\mathcal{Q}}$ and $\tilde{\mathcal{Q}}^{SC}$ [shaded red in Fig.~\ref{fig: Role QFIs Multimode}(a) and (b)]
        \begin{align}
        \label{eq: definition DeltaQ}
            \Delta\tilde{\mathcal{Q}} \equiv \tilde{\mathcal{Q}}^{SC} - \tilde{\mathcal{Q}} = \mathcal{Q}_\text{cond}^{SC} - \mathcal{Q}_\text{cond} \;,
        \end{align}
        where we used in the second step that the Fisher information of the measurement records coincides. 
        Since $\Delta\tilde{\mathcal{Q}}$ quantifies the information contained in the joint state $\rho_{SC}^{(c)}$ that cannot be retrieved from qubit-only measurements, we additionally show in Fig.~\ref{fig: Role QFIs Multimode}(b) the trajectory-averaged QFI of the conditional reduced pseudomode state $\mathcal{Q}^C_\text{cond}$ (dark red dashed) and the trajectory-averaged entanglement entropy $S_\text{vN} = -\mathbb{E}_\text{traj}\big[\mathrm{Tr}[\rho^{(c)}_S \ln \rho^{(c)}_S]\big]$ between the qubit and the pseudomode (purple dotted, well defined since the combined state remains pure for $\eta=1$).

        For short times, we find a discrepancy between the information lost due to the restriction of measuring only the reduced system, $\Delta\tilde{\mathcal{Q}}$, and the information contained in the pseudomode $\mathcal{Q}^C_\text{cond}$.
        A simultaneously nonzero entanglement entropy between the pseudomode and qubit suggests that the remaining inaccessible information is contained in the entanglement of the subsystems. 
        At later times, the entanglement entropy vanishes, resulting in a separable combined state, and $\mathcal{Q}^C_\text{cond}$ coincides exactly with $\Delta\tilde{\mathcal{Q}}$.
        Eventually, $\Delta\tilde{\mathcal{Q}}$ vanishes, since all information has been dissipated into the environment and is now (partially) recovered in the measurement record. 
        For sufficiently long times, restricting the strong measurement to the reduced system is thus free of cost from a metrological perspective.

        Both $\Delta\tilde{\mathcal{Q}}$ and the non-Markovian unraveling QFI $\tilde{\mathcal{Q}}$ in Fig.~\ref{fig: Role QFIs Multimode}(a),(b) exhibit a ladder of local maxima, which are damped due to the dissipation into the residual environment.
        The revival peaks, where each corresponds to a full excitation exchange cycle, are spaced by the period $2\pi/\Omega_R$ with the vacuum Rabi frequency introduced in Appendix~\ref{app: single excitation dynamics} as marked in Fig.~\ref{fig: Role QFIs Multimode}(b), and the oscillations of $\tilde{\mathcal{Q}}$ are shifted by half a cycle with respect to the oscillations in $\Delta\tilde{\mathcal{Q}}$.

        Finally, all QFI curves in Fig.~\ref{fig: Role QFIs Multimode}(a) are bounded from above by the ultimate QFI $\mathcal{Q}_U$ in Eq.~\eqref{eq: general form ultimate QFI}, quantifying the extractable information from performing a strong measurement on the combined state of the system, pseudomodes, and the residual bath. 
        Since $\tilde{\mathcal{Q}}^{SC}$ and $\mathcal{Q}_U$ do not coincide, homodyne detection with $\Phi=0$ is not an optimal unraveling, and some information dissipated into the environment is not recovered in the measurement record.

\section{Environment construction and attainability of the ultimate QFI rate for the non-Markovian BTC}
\label{app: memory tuning many body}
    In this appendix, we construct the structured environment for the BTC in Sec.~\ref{sec: many-body} and show that for this setup, photodetection allows the time-rescaled non-Markovian unraveling QFI $\tilde{\mathcal{Q}}/t$ to saturate the ultimate QFI rate $\bar{r}$ for long measurement times.

    \subsection{Tuning the memory for multiple Bohr frequencies}
    \label{app: tuning memory multiple Bohrs}
        As discussed in Sec.~\ref{sec: isolating memory}, the environment enters the Markovian reference system only through the decay rates $J(\omega_\alpha)$ and Lamb shifts $\delta_{\text{LS}}(\omega_\alpha)$ at the Bohr frequencies $\omega_\alpha$ [see Eq.~\eqref{eq: decay rates and Lamb shifts}].
        For the case of the BTC discussed in Sec.~\ref{sec: many-body}, which is described by the Hamiltonian $H_S=\Omega S_x$ and coupling operator $L=S_-$, one finds three Bohr frequencies $\omega_\alpha=0,\pm\Omega$.
        To ensure a well-defined Markovian reference system, upon increasing the environmental memory, we thus require a constant value of the spectral density at each Bohr frequency and simultaneously vanishing Lamb shifts
        \begin{align}
        \label{eq: conditions SD and Lamb shift multi Bohr freqs}
            J(\omega_\alpha) = \frac{\gamma}{S},\quad \delta_{\text{LS}}(\omega_\alpha)=0, \quad \omega_\alpha\in\{0,\pm\Omega\}\;.
        \end{align}
        We immediately notice that a single pseudomode cannot fulfill the condition in Eq.~\eqref{eq: conditions SD and Lamb shift multi Bohr freqs}, since a single Lorentzian cannot take constant values at $\omega=0,\pm\Omega$ while changing its width.
        This limitation can be bypassed by using multiple pseudomodes, in particular $M=5$ for the present case of three Bohr frequencies. 
        The pseudomodes are placed symmetrically around the system frequency ($\omega=0$ in the rotating frame), with one pseudomode resonant at $\omega_0=0$ and two pairs $(j,\bar{j}), \;j\in\{1,2\}$ symmetrically detuned $\omega_j = -\omega_{\bar{j}}$ [see Fig.~\ref{fig: NonMarkovianBTC}(a)].
        All pseudomodes have equal width $\kappa= \kappa_j = \kappa_{\bar{j}} = \kappa_0$ and pairwise equal weights $G_j = G_{\bar{j}}$, with the additional independent weight of the resonant pseudomode $G_0$.
        As a result of this symmetric setup, we immediately find $\delta_\text{LS}(0)=0$ always and the conditions at $\omega_\alpha=-\Omega$ follow directly from those at $\omega_\alpha=\Omega$.
        What remains are three conditions, namely $J(0)=\gamma/S$, $J(\Omega) = \gamma/S$ and $\delta_\text{LS}(\Omega)=0$ as $\kappa$ is tuned.
        
        To fulfill these three conditions, three independent pseudomode weights are thus required, rendering the five-pseudomode setup the smallest symmetric configuration. 
        With the first symmetric pair detuned at $\omega_{j=1}=\Omega$ and the second pair at $\omega_{j=2}=2\Omega$ [see Fig.~\ref{fig: NonMarkovianBTC}(a)], solving the three conditions $J(0)=\gamma/S$, $J(\Omega) = \gamma/S$ and $\delta_\text{LS}(\Omega)=0$ for the pseudomode weights yields
        \begin{equation}
        \label{eq: pseudomode weights 5 modes}
            \begin{aligned}
                G_0(\kappa) &= \frac{\gamma \kappa D(\Omega)}{S} \frac{128\Omega^4 - 4\kappa^2 \Omega^2 + 3\kappa^4}{512 \Omega^4 (\Omega^2 + \kappa^2)} \;,\\
                G_1(\kappa) &= \frac{\gamma\kappa D(\Omega) D(2\Omega)}{S} \frac{\Omega^2 - \kappa^2/4}{16\Omega^4(\Omega^2 + \kappa^2)} \;, \\
                G_2(\kappa) &= \frac{\gamma \kappa D(\Omega) D(2\Omega) D(3\Omega)}{64 S \Omega^4 (\Omega^2 + \kappa^2)} \;,
            \end{aligned}
        \end{equation}
        where we defined $D(x) = x^2 + \kappa^2/4$. In Fig.~\ref{fig: NonMarkovianBTC}(a), we show the resulting spectral density for different values of the pseudomode dissipation rate $\kappa$, where decreasing $\kappa$ at fixed $\gamma$ introduces memory to the environment (increasing opacity). The Markovian limit is obtained for $\kappa\to\infty$.

        While the pseudomode weights in Eq.~\eqref{eq: pseudomode weights 5 modes} guarantee that the conditions in Eq.~\eqref{eq: conditions SD and Lamb shift multi Bohr freqs} are fulfilled for all values of $\kappa$, together with an always physical spectral density $J(\omega)\ge0$, they entail negative weights $G_j$ for some ranges of $\kappa$, realizable by interacting pseudomodes.
        As discussed in Sec.~\ref{sec: HEOM}, we consider here the case of non-interacting pseudomodes for the sake of simplicity, corresponding to $G_j>0$.
        To ensure $G_j>0$, we thus only consider an admissible range of the $\kappa$-sweep to $\kappa\le2\Omega$. Modes with zero weight, $G=0$, do not contribute and may therefore be omitted. 
        For the time-crystal phase ($\Omega=2\gamma$) in Fig.~\ref{fig: NonMarkovianBTC}, this translates to $\gamma/\kappa\ge 1/4$, whereas in the stationary phase ($\Omega=\gamma/2$) it requires $\gamma/\kappa\ge1$.
        Hence, $\gamma/\kappa=1/4$ is not admissible in the stationary phase and is not shown in Fig.~\ref{fig: NonMarkovianBTC}.
        Moreover, because the associated environment would have less memory than the admissible cases shown ($\gamma/\kappa=1,2$), which already coincide with the Markovian limit, omitting it has no practical consequence.

    \subsection{Attainability of the ultimate QFI rate}
    \label{app: attainability ultimate QFI rate}
        In Sec.~\ref{sec: ultimate QFI}, we introduced the ultimate QFI $\mathcal{Q}_U$ defined in Eq.~\eqref{eq: general form ultimate QFI} as an upper bound for the non-Markovian unraveling QFI $\tilde{\mathcal{Q}}$.
        In this section, we show that for the BTC model with a structured environment (see Sec.~\ref{sec: many-body} and Appendix~\ref{app: tuning memory multiple Bohrs}), $\tilde{\mathcal{Q}}/t$ saturates the ultimate QFI rate $\bar{r}$ in Eq.~\eqref{eq: ultimate QFI rate} for sufficiently long measurement times for photodetection upon exploiting the symmetric pseudomode setup, reminiscent of the twin-field sensors introduced in Ref.~\cite{li2026achievingquantumlimitstwinfield}.
        In particular, the pseudomode output of each symmetric pseudomode pair $(j,\bar{j})$ is first combined on a balanced beam splitter, before being detected via photodetection with unit efficiency, such that the channels
        \begin{align}
        \label{eq: specific measurement scheme 5 modes}
            c_0 = \sqrt{\kappa} a_0 ,\qquad c_{j\pm} = \sqrt{\kappa} \frac{a_j \pm a_{\bar{j}}}{\sqrt{2}} \quad (j=1,2)\;,
        \end{align}
        are monitored. 
        The combined Hamiltonian then
        takes the form 
        \begin{equation}
            \begin{aligned}
                H_{SC} =\; &\Omega S_x + \frac{g_0}{\sqrt{\kappa}}\big(S_- c_0^\dagger + S_+ c_0\big) \\
                &+ \sum_{j=1,2} \bigg[ \sqrt{2} \frac{g_j}{\sqrt{\kappa}} \big(S_- c_{j+}^\dagger + S_+ c_{j+}\big) \\
                &\hspace{35pt}+ \frac{\omega_j}{\kappa}\big(c_{j+}^\dagger c_{j-} + c_{j+} c_{j-}^\dagger\big) \bigg] \;.
            \end{aligned}
        \end{equation}
        
        To show the saturation of the ultimate QFI by the non-Markovian unraveling QFI, we proceed in three steps. First, we derive the general condition for which the unraveling QFI $\tilde{\mathcal{Q}}^{SC}$ of the joint system consisting of the reduced system and pseudomodes (see Eq.~\eqref{eq: unraveling QFI system and pseudomodes} and Appendix~\ref{app: role of the QFI terms} for details) saturates the ultimate QFI for all times $\tilde{\mathcal{Q}}^{SC}(t) = \mathcal{Q}_U(t) \;\forall t$, following the arguments presented in Ref.~\cite{DesigningRobert}.
        We then proceed to show that for the measurement scheme in Eq.~\eqref{eq: specific measurement scheme 5 modes}, this condition is fulfilled.
        Finally, we show that for sufficiently long measurement times, this upper limit is also reached by the non-Markovian unraveling QFI upon taking the measurement time into account as a resource
        \begin{align}
            \lim_{t\to\infty}\frac{\tilde{\mathcal{Q}}(t)}{t} = \lim_{t\to\infty } \frac{\mathcal{Q}_U(t)}{t} = \bar{r} \;.
        \end{align}

        \subsubsection{General saturation condition}
            We first derive a general condition for saturating the ultimate QFI via unraveling.
            Photodetection records are labeled by $r=((k_1,t_1),\dots,(k_n,t_n))$ with click channels ${k_i\in\{0,1\pm, 2\pm\}}$ and detection times ${0\le t_1 \le\dots \le t_n \le t}$, such that the evolution of the unnormalized state of the system and pseudomodes reads~\cite{DesigningRobert}
            \begin{align}
            \label{eq: unnormalized state evolution photodetection}
                |\tilde{\psi}_r\rangle = e^{-iH_\text{eff}(t-t_n)}c_{k_n} \dots c_{k_1} e^{-iH_\text{eff}t_1} \ket{\psi_0}\;.
            \end{align}
            Here, $H_\text{eff} = H_{SC} - \frac{i}{2} \sum_kc_k^\dagger c_k = H_{SC} - \frac{i\kappa}{2} \sum_j a_j^\dagger a_j$ is the effective Hamiltonian of the no-jump evolution and $p_r = \langle \tilde{\psi}_r|\tilde{\psi}_r\rangle$ is the associated trajectory probability. 
            The global state of the joint embedded system and the residual environment is then pure~\cite{DesigningRobert}
            \begin{align}
            \label{eq: global pure state}
                \ket{\Psi_\lambda(t)} = \sum_r |\tilde{\psi}_r\rangle \otimes \ket{r}\;,
            \end{align}
            where $\ket{r}$ are orthonormal, $\lambda$-independent states of the output fields and the sum over $r$ includes the integrals over the click times. 
            The ultimate QFI can then be calculated as $\mathcal{Q}_U=4(\braket{\partial\Psi}{\partial\Psi} - \abs{\braket{\Psi}{\partial\Psi}}^2)$, where $\partial\equiv \partial_\lambda$.
    
            We now define $z_r = \langle\tilde{\psi}_r|\partial\tilde{\psi}_r\rangle$, and immediately find via the product rule $\partial p_r = 2\Re z_r$, and with $\sum_rp_r=1$ accordingly $\sum_r \Re z_r =0$. Together with Eq.~\eqref{eq: global pure state}, the ultimate QFI takes the form
            \begin{align}
            \label{eq: ultimate QFI via z_r}
                \mathcal{Q}_U = 4\sum_r \langle \partial \tilde{\psi}_r | \partial\tilde{\psi}_r \rangle - 4 \Big(\sum_r \Im z_r\Big)^2 \;.
            \end{align}
            Next, we turn to expressing the embedding unraveling QFI $\tilde{\mathcal{Q}}^{SC} = \mathcal{F}[p_\text{traj}] + \sum_r p_r \mathcal{Q}[\rho_{SC}^{(c)}]$ [cf. Eq.~\eqref{eq: unraveling QFI system and pseudomodes}] in terms of $z_r$ to compare it to the expression of the ultimate QFI in Eq.~\eqref{eq: ultimate QFI via z_r}.
            For the contribution of the measurement record, we find $\mathcal{F}[p_\text{traj}] = \sum_r (\partial p_r)^2/p_r = 4\sum_r (\Re z_r)^2/p_r$. For the QFI of the conditional state, we use that $\rho_{SC}^{(c)} = \ket{\phi_r}\bra{\phi_r}$ with $\ket{\phi_r} = |\tilde{\psi}_r\rangle/\sqrt{p_r}$ to find ${\mathcal{Q}[\phi_r] = 4(\langle \partial \tilde{\psi}_r|\partial \tilde{\psi}_r \rangle - \abs{z_r}^2/p_r)/p_r}$. 
            Using these results, the difference between $\tilde{\mathcal{Q}}^{SC}$ and $\mathcal{Q}_U$ takes the form
            \begin{align}
                \mathcal{Q}_U - \tilde{\mathcal{Q}}^{SC} = 4\bigg( \sum_r p_r \theta_r^2 - \Big( \sum_r p_r \theta_r\Big)^2\bigg)\;,
            \end{align}
            with $\theta_r = \Im z_r/p_r$. As a result, the embedding unraveling QFI saturates the ultimate QFI $\tilde{\mathcal{Q}}^{SC} = \mathcal{Q}_U$ if $\theta_r = \Im \langle\tilde{\psi}_r |\partial \tilde{\psi}_r\rangle /p_r=0$ for all records $r$, which corresponds to the saturation condition derived in Ref.~\cite{DesigningRobert} (cf. Ref.~\cite{headley2026} for an optimal adaptive protocol).

        \subsubsection{Saturation of the embedding unraveling QFI}
            To show that for the measurement scheme in Eq.~\eqref{eq: specific measurement scheme 5 modes} the embedding unraveling QFI $\tilde{\mathcal{Q}}^{SC}$ saturates the ultimate QFI $\mathcal{Q}_U$ ($\theta_r=0$), we use an antiunitary symmetry of the embedding.
            Let $\mathcal{K}$ denote complex conjugation in the product basis of the embedding $\ket{S,m} \otimes_j \ket{n_j}$, in which $S_z$, $S_\pm$, $a_j$ and $a_j^\dagger$ are real matrices, and $P$ the unitary that exchanges the occupations of the modes $j$ and $\bar{j}$ of each symmetric pair $(j,\bar{j})$ $j\in\{1,2\}$. 
            We then define the antiunitary operator
            \begin{align}
                \Theta = (e^{i\pi S_z} \otimes P) \mathcal{K} \;,
            \end{align}
            which acts as $\Theta S_\pm \Theta^{-1} = - S_\pm$ and thus $\Theta S_x \Theta^{-1} = -S_x$, $\Theta a_0 \Theta^{-1} = a_0$ and $\Theta a_j \Theta^{-1} = a_{\bar{j}}$.
            For the measurement operators in Eq.~\eqref{eq: specific measurement scheme 5 modes}, this immediately translates to
            \begin{align}
                \Theta c_0 \Theta^{-1} = c_0, \qquad \Theta c_{j\pm} \Theta^{-1} = \pm c_{j\pm} \;.
            \end{align}
            Since all parameters of the system are real, one finds ${\Theta H_{SC} \Theta^{-1} = -H_{SC}}$, and accordingly ${\Theta (-iH_\text{eff})\Theta^{-1} = -iH_\text{eff}}$.
            All building blocks in Eq.~\eqref{eq: unnormalized state evolution photodetection} are thus invariant under the transformation with $\Theta$ up to a sign.
            For an initial state that is symmetric under $\Theta$ up to a $\lambda$-independent phase, which holds, e.g., for ${|\psi_0\rangle=|S,S\rangle\otimes|0\rangle}$ with $\Theta|\psi_0\rangle=e^{i\pi S}|\psi_0\rangle$, we find
            \begin{align}
            \label{eq: transformation unnormalized state under antiunitary}
                \Theta|\tilde{\psi}_r\rangle = (-1)^s e^{i\pi S} |\tilde{\psi}_r\rangle \;.
            \end{align}
            Here, $s$ denotes the number of clicks in the $c_{j-}$ channels.
            Since $\Theta$ is independent of $\lambda$, Eq.~\eqref{eq: transformation unnormalized state under antiunitary} holds analogously for $|\partial\tilde{\psi}_r\rangle$. Since for a general antiunitary transformation $\braket{\Theta u}{\Theta v} = \braket{u}{v}^*$, we find $z_r^* = \langle\Theta \tilde{\psi}_r|\Theta\partial \tilde{\psi}_r\rangle = z_r$ and thus
            \begin{align}
                \theta_r = \frac{\Im z_r}{p_r}=0 \quad \Rightarrow \quad \tilde{\mathcal{Q}}^{SC}(t) = \mathcal{Q}_U(t) \quad \forall t\;.
            \end{align}

        \subsubsection{Asymptotic saturation of the non-Markovian unraveling QFI}
            Both the non-Markovian unraveling QFI $\tilde{\mathcal{Q}}$ and the embedding unraveling QFI $\tilde{\mathcal{Q}}^{SC}$ share the same measurement record and only differ in the final strong measurement. While $\tilde{\mathcal{Q}}^{SC}$ entails the measurement of the combined state of the system and pseudomodes, $\tilde{\mathcal{Q}}$ is restricted to the physically relevant situation of only measuring the reduced system state.
            During the evolution, the information about $\lambda$ contained in the system is continuously dissipated into the residual environment, such that the contribution of the measurement record becomes the dominant component for sufficiently long times, admitting a linear scaling of the QFI with the measurement time (see also Appendix~\ref{app: role of the QFI terms})~\cite{DesigningRobert}.
            Accordingly, we find
            \begin{align}
                \lim_{t\to\infty} \frac{\tilde{\mathcal{Q}}(t)}{t} = \lim_{t\to\infty} \frac{\mathcal{F}[p_\text{traj}](t)}{t} = \lim_{t\to\infty} \frac{\mathcal{Q}_U(t)}{t}=\bar{r} \;,
            \end{align}
            with the rate $\bar{r}$ of the ultimate QFI in Eq.~\eqref{eq: ultimate QFI rate}.

\section{Monitoring an additional Markovian bath}
\label{app: additional Markovian bath}
    In several platforms, the system can additionally couple to a Markovian environment, whose output can then be monitored, as also considered in Ref.~\cite{ShabaniContMeasureNonMark}. 
    In this Appendix, we discuss how the presented framework can be extended to cover such setups.
    With these additional dissipation channels of the system, the pseudomode master equation in Eq.~\eqref{eq: pseudomode master equation} takes the form
    \begin{equation}
    \label{eq: master equation additional Markovian channels}
        \begin{aligned}
            \dot{\rho}_{SC} = &-i[H_{SC},\rho_{SC}] + \sum_{j=1}^M \kappa_j \mathcal{D}[a_j]\rho_{SC}\\
            &+ \sum_{l} \Gamma_l \mathcal{D}[A_l]\rho_{SC}\;,
        \end{aligned}
    \end{equation}
    with the system-only jump operators $A_l$ and associated dissipation rates $\Gamma_l$.
    Since system operators are unaffected by the substitution relations in Eqs.~\eqref{eq: subst rel 1} and~\eqref{eq: subst rel 2}, we immediately find the unconditional HEOM as
    \begin{equation}
        \begin{aligned}
            \dot{\rho}^{(\vec{n}, \vec{m})} &= \mathcal{U}\rho^{(\vec{n}, \vec{m})} + \sum_l \Gamma_l \mathcal{D}[A_l]\rho^{(\vec{n}, \vec{m})}\\
            &\equiv \mathcal{U}'\rho^{(\vec{n}, \vec{m})} \;,
        \end{aligned}
    \end{equation}
    where we defined the modified unconditional HEOM super-operator $\mathcal{U'}$.

    Each of the additional Markovian channels can be monitored with detection efficiency $\eta'_l$ by accordingly splitting the dissipators in Eq.~\eqref{eq: master equation additional Markovian channels} into an unmonitored and a monitored part and unraveling the latter.
    Since the corresponding measurement terms in the resulting SME only involve system operators, the application of the substitution relations is analogously trivial. 
    For homodyne detection of both environments, for instance, following the steps in Appendix~\ref{app: Homodyne detection} immediately yields
    \begin{equation}
    \label{eq: conditional state hierarchy homodyne additional Markovian env}
        \begin{aligned}
            \d\rho^{(\vec{n},\vec{m})} \!&= \mathcal{U}'\rho^{(\vec{n}, \vec{m})}\d t
              -\sum_{j=1}^M \sqrt{\eta_j\kappa_j}\Big\{ \langle X_{\Phi_j}\rangle \rho^{(\vec{n},\vec{m})}\\
              &+\!\frac{i}{g_j} \!\left( \rho^{(\vec{n}+\vec{e}_j,\vec{m})} e^{-i\Phi_j} - \rho^{(\vec{n},\vec{m}+\vec{e}_j)} e^{i\Phi_j}\right)\!\Big\}\d W_j \\
              &+\sum_l \sqrt{\eta'_l\Gamma_l} \Big\{A_l \rho^{(\vec{n}, \vec{m})}e^{-i\Phi_l'} + \rho^{(\vec{n}, \vec{m})} A_l^\dagger e^{i\Phi_l'}\\
              &-\langle A_le^{-i\Phi_l'} + A_l^\dagger e^{i\Phi_l'}\rangle \rho^{(\vec{n}, \vec{m})}\Big\} \d W_l'\;,
        \end{aligned}
    \end{equation}
    with the homodyne angles $\Phi_l'$ of the channels of the Markovian bath and corresponding Wiener increments $\d W'_l$. The last two lines of Eq.~\eqref{eq: conditional state hierarchy homodyne additional Markovian env} are precisely the measurement backaction generated by the monitoring of the additional Markovian environment. 
    Analogous to Appendix~\ref{app: Homodyne detection}, the sensitivity hierarchy $\d\tau^{(\vec{n}, \vec{m})}$ then takes the same form with an additional source term ${-i[\partial_\lambda H_S, \rho^{(\vec{n}, \vec{m})}]\d t}$.
    Setting $\eta_j=0\; \forall j$ amounts to leaving the non-Markovian environment unmonitored and only monitoring the Markovian one.

    The ultimate QFI for such settings can readily be computed via the deformed HEOM in Eq.~\eqref{eq: deformed HEOM} with the additional term $\sum_l \Gamma_l \mathcal{D}[A_l]\bar{\rho}^{(\vec{n}, \vec{m})}$ accounting for the Markovian bath.

\end{document}